\documentclass[11pt,a4paper]{article}
\usepackage[margin=27mm,top=26mm,bottom=26mm,headheight=15pt]{geometry}
\usepackage{amsmath,amssymb,amsthm,booktabs,xcolor,fancyhdr,microtype}
\usepackage[numbers,sort&compress]{natbib}
\usepackage{tikz}
\usepackage{flafter}
\usepackage[unicode,bookmarksnumbered=true]{hyperref}
\definecolor{navy}{HTML}{142F46}
\definecolor{teal}{HTML}{005E5A}
\definecolor{slate}{HTML}{42586C}
\hypersetup{colorlinks=true,urlcolor=teal,linkcolor=teal,citecolor=teal,
  pdftitle={From One Bit to Logarithmic Messages: Efficient Computation in Anonymous Dynamic Networks},
  pdfauthor={Niccolò Castronuovo, Alberto Dennunzio, Luciano Margara},
  pdfsubject={Distributed counting, input frequencies, and simultaneous termination},
  pdfkeywords={anonymous dynamic networks, one-bit broadcast, counting, termination}}
\newtheorem{thm}{Theorem}
\newtheorem{cor}[thm]{Corollary}
\newtheorem{lem}{Lemma}[section]
\newtheorem{prop}[thm]{Proposition}
\theoremstyle{definition}
\newtheorem{example}{Example}[section]
\newcommand{\prob}[1]{{\upshape\scshape #1}}
\newcommand{\IF}{\prob{Input Frequency}}
\newcommand{\IM}{\prob{Input Multiset}}
\newcommand{\CC}{\prob{Counting}}
\newcommand{\OBC}{\prob{OneBit-Counting}}
\newcommand{\OBM}{\prob{OneBit-Multiset}}
\newcommand{\LM}{\prob{Log-Multiset}}
\newcommand{\LF}{\prob{Log-Frequency}}
\newcommand{\given}[1]{{\upshape[$#1$]}}
\newcommand{\doi}[1]{\href{https://doi.org/#1}{\nolinkurl{doi:#1}}}
\newcommand{\B}{B_{\max}}
\newcommand{\Dmin}{\bar\Delta}
\newcommand{\topk}{\mathrm{top}}
\newcommand{\pay}{\mathrm{out}}
\newcommand{\gain}{\mathrm{in}}
\newcommand{\OR}{\mathsf{OR}}
\newcommand{\ind}{\mathbf{1}}
\newcommand{\lead}[1]{\par\smallskip\noindent\textbf{#1.}\enspace}
\newcommand{\algo}[2]{\par\medskip\noindent
  {\color{navy}\rule{\linewidth}{.65pt}}\par\nobreak
  \noindent\textbf{Algorithm #1.}\enspace\textit{#2}\par\nobreak
  \vspace{-2pt}\noindent\rule{\linewidth}{.25pt}\par\nobreak}
\newcommand{\donealgo}{\par\nobreak\noindent\rule{\linewidth}{.5pt}\par\medskip}
\newcommand{\pl}[2]{\par\noindent\makebox[1.9em][r]{\scriptsize\color{slate}#1\quad}%
\hangindent=1.9em\hangafter=1 #2}
\newcommand{\kw}[1]{\textbf{#1}}

\begin{document}
\thispagestyle{plain}
\begin{center}
  {\LARGE\bfseries\color{navy}From One Bit to Logarithmic Messages:\\[3pt]
  Efficient Computation in\\[3pt]Anonymous Dynamic Networks\par}
  \vspace{12pt}
  {\large Niccol\`o Castronuovo$^{1,\ast}$\qquad Alberto Dennunzio$^{2}$\qquad
  Luciano Margara$^{1}$\par}
  \vspace{7pt}
  {\small $^{1}$Department of Computer Science and Engineering,
  University of Bologna, Cesena, Italy\\[2pt]
  $^{2}$Department of Informatics, Systems and Communication,\\
  University of Milano-Bicocca, Milan, Italy\\[3pt]
  $^{\ast}$Corresponding author\enspace
  \href{mailto:niccolo.castronuovo2@unibo.it}{\texttt{niccolo.castronuovo2@unibo.it}}\par}
\end{center}
\begin{abstract}
We study deterministic computation by $n$ anonymous agents that communicate in
synchronous rounds over a network whose links may change arbitrarily from round
to round. In each round, every agent broadcasts one message to its current
neighbors. Some agents are marked as leaders, and all agents know how many
leaders there are. With one-bit messages on connected simple graphs, we show
that the agents can compute $n$ exactly and halt simultaneously within
$O(n^3\log n)$ rounds. They initially know no bound on $n$, and they learn their
degree in a round only after sending. The main step is a procedure of $O(n^3)$
rounds, with logarithmic working memory, after which all agents hold the same
number $U$ with $n\le U<8n$. The total cost equals the one previously known for
agents that are given a linear upper bound on $n$ in advance. The result extends
to every computable function of the multiset of inputs, within
$O(n^3\log n+n^2\B)$ rounds for inputs of at most $\B$ bits. With messages and
inputs of $O(\log n)$ bits, we obtain two further results. Without leaders,
agents that know an upper bound $D$ on the time needed to broadcast a message to
the whole network compute the exact frequency of each input in $O(nD)$ rounds.
With leaders, agents compute the multiset of inputs in $O(n^3)$ rounds, or in
$O(n^2)$ rounds if they learn their degree in each round before sending.
\end{abstract}


\section{Introduction}\label{intro}
Consider $n$ agents that want to compute a function of data distributed among
them, for example the number of agents or the result of a vote. The agents have
no identifiers and run the same deterministic program. They communicate in
synchronous rounds. In each round, every agent sends one message to all its
current neighbors and receives their messages, without learning who sent which
message. The links may change arbitrarily from one round to the next. An
algorithm for such an \emph{anonymous dynamic network} must work for every sequence of connected communication graphs. Unless otherwise stated, these graphs are undirected and simple.

Each agent holds an input value. We study three tasks.
\begin{itemize}
\setlength{\itemsep}{0pt}\setlength{\topsep}{2pt}
\item \CC: compute the number $n$ of agents.
\item \IM: compute, for each input value, the number of agents that hold it.
\item \IF: compute, for each input value, the fraction of agents that hold it.
\end{itemize}
We require \emph{termination}: all agents must output the correct answer and halt
in the same round. Thus an agent must also know that its answer is correct.

The first two tasks are impossible if nothing distinguishes the agents. Consider
two cycles of different sizes in which all agents hold the same input. All agents of both cycles start in the same state and receive two identical messages in each round, so they cannot tell in which of
the two networks they are. The usual remedy is to mark some agents as \emph{leaders} and to assume that all agents know the number
$\ell\ge1$ of leaders. An
algorithm for \IF{} then also solves the other two tasks. If the mark is treated as
part of the input, the algorithm returns the fraction $\rho=\ell/n$ of leaders, which yields $n=\ell/\rho$ and then all numbers of agents.

The difficulty of a task depends on the size of the messages and on what the agents
know in advance. We consider \emph{one-bit} messages and \emph{logarithmic}
messages, which have $O(\log n)$ bits. A problem is a task together with a message
size, indicated by the prefix \prob{OneBit} or \prob{Log}, and with the information about
the network that is given to the agents, written in square brackets:
\begin{itemize}
\setlength{\itemsep}{0pt}\setlength{\topsep}{2pt}
\item\given{U}: an upper bound $U$ on the number $n$ of agents;
\item\given{\Delta}: an upper bound $\Delta$ on the degree of every agent in every
round;
\item\given{\deg}: in each round, every agent is told its degree \emph{before} it
sends its message;
\item\given{d}: an upper bound $d$ on the diameter of the graph of each round;
\item\given{D}: an upper bound $D$ on the number of rounds that a message needs to
reach all agents if everyone who has received it keeps forwarding it.
\end{itemize}
Without \given{\deg}, an agent learns its degree in a round only after sending, by
counting the messages it receives. In the counting and multiset problems the agents always know the number $\ell\ge1$ of leaders, whereas the
frequency problems have no leaders. If there are no brackets, the agents know nothing else about the network. For
example, \OBC{} is the problem of computing $n$ with one-bit messages when only $\ell$ is known.

The main obstacle in these problems is termination. Since the graph is always connected, a message that is forwarded by all its receivers reaches the whole network within $n-1$
rounds. Agents that do not know $n$ cannot use this fact to decide when to stop, but a common number $U\ge n$ would be sufficient. We
call such a number a \emph{population bound}. The central question of this paper is how
fast agents can compute a population bound with short messages.

\subsection{Previous work}\label{prior}
Suppose first that the message size is not limited. Di Luna and Viglietta~\cite{full}
solve \IM{} with history trees, which are data structures that record which agents have
received the same messages so far. For connected undirected graphs, possibly with parallel links, their Theorem~5.2 gives termination within $(\ell^2+\ell+1)(n-1)+1$
rounds.
In later work~\cite{directed} they determine the exact worst-case number of rounds for
\CC{} on strongly connected directed graphs. Their upper bounds also hold for undirected
graphs, so $2n-1$ rounds suffice for every $\ell$. Kowalski and Mosteiro~\cite{km} use a
different method, called \emph{mass distribution}. Each agent holds a number, repeatedly exchanges fractions of it with its neighbors, and draws conclusions about $n$ from the results. This solves \CC{} in
$O(n^{4+\varepsilon}\log^3 n/\ell)$ rounds for any constant $\varepsilon>0$.

For logarithmic messages, Di Luna and Viglietta~\cite{congested} transmit a compressed
history tree piece by piece. They solve \LM{} in $O(n^3)$ rounds if $\ell=1$, even with parallel edges, and
\LF\given{D} in $O(Dn^2)$ rounds. They leave open whether the cubic running time can be
reduced. Kowalski and Mosteiro~\cite{kmspace} adapt mass distribution to messages and
internal memory of $O(\log n)$ bits, with an additional external memory. Their bound for
\CC{} is $n^{5+2\varepsilon}/\ell$ rounds up to logarithmic factors. It improves to
$n^{3+2\varepsilon}/(\ell\iota^2)$ if the agents know a lower bound $\iota>0$ on the
isoperimetric number of every graph, that is, on the smallest ratio between the number of
edges leaving a set of at most $n/2$ agents and the size of this set.

One-bit messages were introduced in this context by Blanc, Di Luna, and
Viglietta~\cite{bit}. An agent then learns only how many of its neighbors sent a one and
how many sent a zero. Long messages cannot be sent bit by bit, because the neighbors may
change between one bit and the next. Their algorithms divide the agents into classes and
derive linear equations for the sizes of the classes. They solve \OBC\given{U} in
$O(Un^2\log n)$ rounds (Corollary~5.9), and in $O(n^3\log^2 n+U)$ rounds if $\ell=1$
(Section~7.1). Without a population bound, they solve \OBC\given{\deg} in
$O(n^{n+1}\log n)$ rounds (Corollary~5.12). For $\ell=1$ and no information about the
network, the outputs of the algorithm in their Section~7 are correct after polynomially
many rounds, but the agents never know that this has happened. We are not aware of any
earlier algorithm for \OBC.

\subsection{Our results}
We show that \OBC{} can be solved in $O(n^3\log n)$ rounds. This is also the cost of the
algorithm in~\cite{bit} for \OBC\given{U} with $U=O(n)$. Hence the lack of a population bound does not increase the known asymptotic cost of counting. The main step is a new
algorithm that computes a population bound $U$ with $n\le U<8n$ in $O(n^3)$ rounds with one-bit messages. The result extends to \OBM{} and thus to all
computable functions of the multiset.

With logarithmic messages, we solve \LF\given{D} in $O(nD)$ rounds instead of $O(Dn^2)$, which is quadratic instead of cubic if $D$ is of
order $n$. We solve \LF\given{U} in $O(n^2+U)$ rounds. It follows that \LM{} can be solved in $O(n^3)$ rounds for every $\ell\ge1$ on
simple graphs, whereas the algorithm in~\cite{congested} requires $\ell=1$ but allows parallel edges. With additional information the cubic bound can be reduced, namely to $O(n^2)$ rounds for \LM\given{\deg} and to
$O(n^2\min\{d,n\})$ rounds for \LM\given{d}.
Table~\ref{tab:bounds} compares our bounds with the best previous ones that we are aware of.
It does not include the bound of~\cite{kmspace} for a known $\iota$, which is smaller than our
cubic bound if $\iota$ is constant and $\ell$ is large.

\begin{table}[tb]
\centering\small
\caption{Number of rounds for each problem. The first six rows assume simple graphs. The last two allow parallel edges, provided that the number of edges in each
round is polynomial in $n$. Every input has at most $\B$ bits, and $\B=O(\log(n+1))$ for logarithmic messages. The number $q$ is
the number of distinct inputs, $\varepsilon>0$ is any constant, and $\widetilde O$ hides logarithmic factors.}\label{tab:bounds}
\smallskip
\renewcommand{\arraystretch}{1.16}
\setlength{\tabcolsep}{2pt}
\begin{tabular*}{\linewidth}{@{\extracolsep{\fill}}llll@{}}
\toprule
Problem & Rounds & Result & Best previous bound\\
\midrule
\OBC & $O(n^3\log(n+1))$ & Thm.~\ref{t:bitexact} & for \given{\deg}: $O(n^{n+1}\log n)$~\cite{bit}\\
\OBC\given{\Delta} & $O(n^3\log(\min\{\Delta,n\}+1))$ & Thm.~\ref{t:bitexact} & as above\\
\OBM & $O(n^3\log(n+1)+n^2\B)$ & Cor.~\ref{c:universal} & for \given{\deg}: $O(n^n\B+n^{n+1}\log n)$~\cite{bit}\\
\midrule
\LM & $O(n^3)$ & Thm.~\ref{t:clip} & $O(n^3)$ for $\ell=1$~\cite{congested},\\
 & & & $\widetilde O((q+n/\ell)\,n^{4+2\varepsilon})$~\cite{kmspace}\\
\LM\given{d} & $O(n^2\min\{d,n\})$ & Thm.~\ref{t:clip} & as above\\
\LM\given{\deg} & $O(n^2)$ & Thm.~\ref{t:degree} & as above\\
\midrule
\LF\given{D} & $O(nD)$ & Thm.~\ref{t:ratio} & $O(Dn^2)$~\cite{congested}\\
\LF\given{U} & $O(n^2+U)$ & Thm.~\ref{t:loose} & $O(Un^2)$~\cite{congested}, with $D=U$\\
\bottomrule
\end{tabular*}
\end{table}
\subsection{Main ideas}\label{ideas}
We first explain how agents compute a population bound with one-bit messages. Since $n$ is
unknown, they try the guesses $h=\ell,2\ell,4\ell,\ldots$ for $n$ one after the other. We call
the attempt with a fixed guess $h$ a \emph{trial}. The number of rounds of a trial is given by a fixed formula in $h$ and does not depend on $n$ or on the graphs. All agents start the first trial in round one with the same guess $h=\ell$. By counting rounds, each agent knows when the trial ends, so all agents end it in the same round. At the end of a trial, each agent performs a test on its
own state, which it passes or fails. The test has two properties.
\begin{enumerate}
\setlength{\itemsep}{0pt}\setlength{\topsep}{2pt}
\item[(P1)] If $h\ge n$, all agents pass.
\item[(P2)] For every value of $n$, fewer than $4h$ agents pass.
\end{enumerate}
An agent that fails sends an alarm, which is forwarded for $4h$ rounds by everyone who receives
it. If some agent has failed, then by~(P2) fewer than $4h$ agents are initially unaware of the failure, and at least one of them hears the alarm
in each round because the graph is connected. Hence after $4h$ rounds all agents know that the trial has failed, and they continue with
the guess $2h$. If no agent has failed, nobody hears an alarm, all $n$ agents have passed, and $n<4h$
by~(P2). The agents then stop with the population bound $U=4h$. By~(P1), the last guess is
smaller than $2n$, so $U<8n$. This combination of guesses, tests, and alarms is already used
in~\cite[Section~5.1]{km}, and a related one in~\cite{bit}. Our contribution is a test with the
properties (P1) and~(P2) that works with one-bit messages.

The test is based on mass distribution. The authors of~\cite{bit} remark that the known methods of
this type exchange numerical values and have no direct counterpart for one-bit messages.
Algorithm~1 in Section~\ref{sec:bit} is such a counterpart. Each agent holds a number of units of credit, called its \emph{balance}. At the beginning of a trial, the
leaders together have $32h^2$ units, and the other agents have none. An agent passes the test if it has at least $16h$ units at
the end. In each round there is a threshold known to all agents. An agent sends a one if its balance is at least the threshold, and a zero otherwise. Then each agent that sent a one gives one
unit to each neighbor that sent a zero. Every agent can count the units that it has to give or to
receive. Agents on the same side of the threshold exchange nothing. Therefore the threshold is not fixed but runs repeatedly through the
integers from $17h$ to $31h$.

If the total credit were constant, at most $2h$ agents could pass, and (P2) would hold. The difficulty is that an agent learns its degree only
after sending. An agent may give at most $h$ units in one round, so that at least $16h$ units remain. If it sent a one and then discovers
that more than $h$ neighbors sent a zero, it does not pay. These neighbors do not notice this and still add one unit to their balances. Such a
transfer is \emph{unpaid}. It creates new credit, whose amount may grow with $n$. The agent that does not pay keeps its balance and takes no
further part in the transfers of this trial. To prove~(P2), suppose that at least $4h$ agents reach a balance of
$16h$, and let $S$ be the set of the first $4h$ of them. Until $S$ is complete, every agent that sends a one belongs to $S$, because all
thresholds are larger than $16h$. Hence no credit enters $S$ from outside. Each agent of $S$ fails to pay in at most one round, and in this round each other agent of $S$ receives at most one unit from it, because the
graph is simple. Hence at most $(4h)^2$ units are created inside $S$, however large
the network is. The agents of $S$ thus have at most $32h^2+16h^2=48h^2$ units. This is a contradiction, since each of these $4h$ agents has at least
$16h$ units, which gives at least $64h^2$ units in total.

To prove~(P1), we show that the credit spreads over all agents fast enough if $h\ge n$. The sum of the squared balances, which is often used for this purpose, may increase here. Instead, for each $k$, we bound
the sum of the $k$ largest balances by a number $\Gamma_k$, where $\Gamma_k$ is a strictly concave
function of $k$. If $a$ agents of a set receive units from $b$ agents outside the set, the set gains at
most $ab$ units, and the strict concavity leaves room for this gain. Therefore the bounds $\Gamma_k$ remain valid after every round. Their sum is $O(h^3)$ at the beginning. As long as some agent does not have
enough credit to pass, one of them can be decreased by one in a constant fraction of the rounds. Hence $O(h^3)$ rounds suffice for a trial, and all
trials take $O(n^3)$ rounds.

Once a population bound is known, the agents solve the three tasks. With logarithmic messages, they divide
the population into classes. If each agent of a class $X$ has $a$ neighbors in a class $Y$, and each agent of
$Y$ has $b$ neighbors in $X$, then counting the edges between $X$ and $Y$ from both sides gives $a|X|=b|Y|$ and
thus the ratio $|X|/|Y|$. If these numbers of neighbors are not constant on a class, the class is split. We observe that a split does not affect the known
ratios between the other classes. For this reason, it is sufficient to compare $O(n)$ pairs of classes. With one-bit messages, we use
the linear equations of~\cite{bit} with a simpler rule for splitting classes. For \LM\given{\deg} and \LM\given{d}, the population bound
is computed by similar trials, in which larger amounts of credit are transferred in fewer rounds.

The remainder of the paper is organized as follows. Section~\ref{model} contains the model and the results.
Sections~\ref{sec:ratios} and~\ref{sec:verify} treat the frequency problems, Sections~\ref{sec:bit} and~\ref{sec:cut} the one-bit
problems, and Sections~\ref{sec:metropolis} and~\ref{sec:clipped} the multiset problems with logarithmic messages.
Section~\ref{discussion} contains lower bounds for our transfer rules. Section~\ref{sec:window} extends the one-bit results to networks
that are connected only over several rounds.

\section{Model and main results}\label{model}
\subsection{Communication and local information}
Let $V$ be a finite nonempty set of $n$ agents. The rounds are numbered $1,2,\ldots$, and all agents
start in round one. In round $t$ the agents communicate along the edges of an undirected graph
$G_t=(V,E_t)$, which we call the \emph{snapshot} of round $t$. The sequence $G_1,G_2,\ldots$ is not known
to the agents. It may be any sequence that satisfies the assumptions of the problem. An algorithm solves a problem within a given number of rounds if
it does so for every such sequence. This requirement is often expressed by
saying that an adversary chooses the snapshots.

Unless otherwise specified, each snapshot is simple and connected. When we allow multigraphs, each
parallel edge carries a separate copy of the message. There are no self-loops.

In each round, an agent broadcasts one message on all its incident edges, receives the multiset of the
messages of its neighbors, and updates its state. It cannot recognize a neighbor from an earlier round. A
\emph{one-bit} message is an element of $\{0,1\}$, and a \emph{logarithmic} message has $O(\log(n+1))$
bits. All logarithms are to base two. We write $\log(n+1)$ in our bounds so that they are positive for
$n=1$. The cost of an algorithm is its number of rounds. Local computations and memory are not limited unless we say so.

Let $\deg_t(v)$ be the degree of agent $v$ in $G_t$. In the problems marked \given{\deg}, agent $v$ knows
$\deg_t(v)$ when it chooses its message for round $t$. Otherwise it learns this number at the end of the
round. The other types of information are positive integers known to all agents. A \emph{population bound}
$U$ satisfies $U\ge n$, and a \emph{degree bound} $\Delta$ satisfies $\deg_t(v)\le\Delta$ for all $v$
and $t$. If $d$ is a \emph{snapshot diameter bound}, any two agents are joined by a path of at most $d$
edges in each $G_t$. The meaning of a \emph{dynamic diameter bound} $D$ is the following. If some agent
knows a message at the beginning of any round, and every agent that knows it broadcasts it in each round,
then all agents know it after $D$ rounds. The smallest possible values of $d$ and $D$ can be very different,
because a path in $G_t$ may disappear before a message has traversed it.

\subsection{Tasks, outputs, and termination}
Each agent $v$ holds an input $\lambda_v$, which is a positive integer. Let
$\B=\max_v\lceil\log(\lambda_v+1)\rceil$ be the maximum number of bits of an input. For logarithmic messages we
assume $\B=O(\log(n+1))$. For one-bit messages we make no assumption on $\B$, and the agents need not know it.
In problems with leaders, each agent $v$ also holds a flag $b_v\in\{0,1\}$, which is $1$ if and only if $v$ is a
leader. All agents know the number $\ell=\sum_v b_v\ge1$ of leaders. This assumption cannot be dropped, since
\CC{} is impossible if $\ell$ is unknown~\cite[Theorem~1]{km}.

For a positive integer $a$, let $N_a$ be the number of agents with input $a$, and let $q$ be the number of values
$a$ with $N_a>0$. The required outputs are the number $n$ for \CC, the set $\mathcal M=\{(a,N_a):N_a>0\}$ for \IM,
and the set $\{(a,N_a/n):N_a>0\}$ of exact rational frequencies for \IF. An algorithm solves a task \emph{with
simultaneous termination} if all agents output the correct result and halt in the same round. We require this in all
our problems. All agents can then start a further procedure together. We also use a weaker notion. An algorithm
\emph{stabilizes} within $t$ rounds if the outputs of all agents are correct from round $t$ on. The agents need not know when this happens.

\subsection{Statements of the results}
We begin with one-bit messages. The first theorem is the main technical result of the paper. It states that agents without any information about the network can compute a population bound of order $n$. With this bound, they can then
determine $n$ exactly (Theorem~\ref{t:bitexact}).
\begin{thm}[Population bound with one-bit messages]\label{t:bound}
Suppose that all snapshots are simple and connected and that the agents know the number $\ell\ge1$ of leaders but have
no information about the network. With one-bit messages, the agents can compute a common integer $U$ with $n\le U<8n$ and
stop simultaneously within $O(n^3)$ rounds. Each agent uses $O(\log(n+1))$ bits of working memory.
\end{thm}

\begin{thm}[Counting with one-bit messages]\label{t:bitexact}
The problem \OBC{} can be solved in $O(n^3\log(n+1))$ rounds, and \OBC\given{\Delta} in
$O(n^3\log(\min\{\Delta,n\}+1))$ rounds. The constants do not depend on $\ell$.
\end{thm}
The agents can also compute the input
multiset and then evaluate any function of it locally.
\begin{cor}[Universal computation with one-bit messages]\label{c:universal}
The problem \OBM{} can be solved in $O(n^3\log(n+1)+n^2\B)$ rounds. Within the same number of rounds, the agents can
compute every total computable function of the input multiset with simultaneous termination. If a degree bound $\Delta$ is
known, the number of rounds is $O(n^3\log(\min\{\Delta,n\}+1)+n^2\B)$.
\end{cor}
The first term dominates if $\B=O(n\log(n+1))$. Without a degree bound, the costs in Theorem~\ref{t:bitexact} and Corollary~\ref{c:universal} are the same as in~\cite{bit} for agents that know $U=O(n)$ in advance.

We now turn to logarithmic messages. The next two theorems concern frequencies and need no leaders. They also hold for connected multigraphs with polynomially
many edges.
\begin{thm}[Frequencies with a dynamic diameter bound]\label{t:ratio}
The problem \LF\given{D} can be solved in at most $(q+1)D+(3n-1-2q)(1+2D)$ rounds, where $q$ is the number of distinct inputs. This is
$O(nD)$.
\end{thm}
\begin{thm}[Frequencies with a population bound]\label{t:loose}
The problem \LF\given{U} can be solved in $O(n^2+U)$ rounds. Agents without any information about the network can
stabilize to the input frequencies within $O(n^2)$ rounds.
\end{thm}
In a problem with leaders, the agents can apply Theorem~\ref{t:loose} to the \emph{flagged inputs} $(\lambda_v,b_v)$ as
soon as they have computed a population bound $U$. The frequency of the flag $1$ is $\rho=\ell/n$. Hence the agents obtain
$n=\ell/\rho$ and, after multiplying all frequencies by $n$, the input multiset. The cost is $O(n^2+U)$ rounds. The remaining results, which assume simple connected snapshots, follow in this way from three methods for
computing~$U$.
\begin{thm}[Multiset with known degrees]\label{t:degree}
The problem \LM\given{\deg} can be solved in $O(n^2)$ rounds.
\end{thm}
\begin{thm}[Multiset without known degrees]\label{t:clip}
The problem \LM{} can be solved in $O(n^3)$ rounds, and \LM\given{d} in $O(n^2\min\{d,n\})$ rounds.
\end{thm}

\section{Frequencies from ratios of class sizes}\label{sec:ratios}
This section proves Theorem~\ref{t:ratio}. There are no leaders, and all agents know $D$. The agents maintain a
partition of $V$ into classes and learn the ratios between the sizes of the classes. In each step they select two classes and count the edges between them from both sides. This either determines
the ratio of the two sizes or shows that one of the classes must be split.

All common decisions are made by \emph{floods}. To compute the minimum of values held by the agents, each agent
broadcasts in every round the smallest value that it has seen so far, starting with its own. After $D$ rounds every
agent knows the minimum, by the definition of $D$. A maximum is computed in the same way, and a fixed number of minima
and maxima can be computed in the same $D$ rounds by broadcasting tuples. An agent that has no value to contribute uses
a special null symbol, which the other agents ignore. The result of a flood is null only if no agent contributes a value.

\subsection{Classes, groups, and the invariant}
The agents are partitioned into nonempty \emph{classes}. All agents of a class have the same input. Each class has a
positive integer as its \emph{code}, and each class $X$ has a positive rational number $w_X$ as its \emph{weight}. The
classes are in turn partitioned into \emph{groups}. Two classes are in the same group if the algorithm has already
determined the ratio of their sizes. This ratio is stored in the weights, that is,
\begin{equation}\label{eq:ratio}
 \frac{w_X}{w_Y}=\frac{|X|}{|Y|}
 \quad\text{whenever classes $X$ and $Y$ belong to the same group.}
\end{equation}
All agents hold the same table with the code, the input, the group, and the weight of each class, and each agent knows the code of its own
class. The sizes of the classes are not known.

If a class is split later, the ratios between the other classes of its group remain known. For example, if the algorithm has found
$|X|/|Y|=2/3$ and $|Y|/|Z|=3/5$ and $Y$ is split afterwards, the equality $|X|/|Z|=2/5$ still holds.

At the beginning, there is one class for each input that occurs, with weight one and in a group of its own. To create
this table, the agents find the distinct inputs in increasing order. Each flood computes the smallest input that is larger
than the previous one, and a last flood returns null. The codes $1,\ldots,q$ are assigned in this order. This takes
$(q+1)D$ rounds.

\subsection{One phase}
As long as there is more than one group, the
agents perform a \emph{phase} with three steps.
\begin{enumerate}
\setlength{\itemsep}{1pt}\setlength{\topsep}{1pt}
\item \textit{Select two classes.}
In one round, every agent broadcasts the code of its class. Agent $v$ stores, for each class $Z$, the number $\nu_v(Z)$ of
its neighbors in $Z$. If $v$ has neighbors in classes of other groups, it chooses among these classes the one with the smallest code. It proposes the pair
that consists of this code and the code of its own class, in increasing order. Otherwise it proposes null. A flood computes the
lexicographically smallest proposed pair. Let $X$ and $Y$ be its classes, where $X$ has the smaller code.
\item \textit{Compare the numbers of neighbors.}
One flood computes the minimum and the maximum of $\nu_v(Y)$ over all $v\in X$, and the minimum and the maximum of
$\nu_v(X)$ over all $v\in Y$. All these numbers refer to the single round of step~1 and may be zero.
\item \textit{Merge two groups or split a class.}
Suppose first that $\nu_v(Y)$ has the same value $a$ for all $v\in X$ and that $\nu_v(X)$ has the same value $b$ for all
$v\in Y$. Both values are positive, since at least one edge joins $X$ and $Y$. Counting the edges between $X$ and $Y$ from
both sides gives $a|X|=b|Y|$. The agents multiply all weights in the group of $Y$ by $aw_X/(bw_Y)$ and merge this group with
the group of $X$.

Suppose now that $\nu_v(Y)$ is not constant for $v\in X$ or that $\nu_v(X)$ is not constant for $v\in Y$. In the first case the agents
split $X$, and otherwise they split $Y$. The first part consists of the agents that attain the minimum, and the second part of the
remaining agents of the class. The first part keeps the code, and the second part receives the smallest unused code. Each part keeps the input, receives weight one, and
forms a new group of its own. A group that becomes empty is deleted.
\end{enumerate}

\begin{proof}[Proof of Theorem~\ref{t:ratio}]
We first show that every phase can be carried out and preserves~\eqref{eq:ratio}. If there is more than one group, the
agents whose classes belong to one fixed group form a nonempty proper subset of $V$. As the snapshot is connected, some edge
leaves this subset, so at least one pair is proposed. After a merge, the new weights satisfy $w_Y/w_X=a/b=|Y|/|X|$. Together
with~\eqref{eq:ratio} for the two old groups, this yields~\eqref{eq:ratio} for the merged group. The same double counting is
used in Lemma~4.1 of~\cite{full}. A split does not change the size of any other class, so the ratios between the other
classes remain correct. Both parts are nonempty because the minimum and the maximum differ. All agents know both and update the table in the same way.

We now bound the number of phases. Let $m$ be the current number of classes and $g$ the current number of groups. The integer
$3m-g$ is $2q$ at the beginning and never exceeds $3n-1$. A merge decreases $g$ by one. A split increases $m$ by one and $g$ by at most two. Hence $3m-g$ increases in every phase, and there are at most $3n-1-2q$ phases of $1+2D$ rounds.

When a single group is left, $|X|/n$ is the weight $w_X$ divided by the sum of all weights. The agents add these fractions over the
classes with the same input and halt together.

It remains to show that the messages are logarithmic. The agents transmit only codes, which are at most $n$, inputs, and numbers of neighbors, which are polynomial in $n$. The weights are computed
locally.
\end{proof}

The table and the numbers $\nu_v(Z)$ take $O(n\log(n+1))$ bits if one weight in each group is always scaled to $1$, because
by~\eqref{eq:ratio} every weight is then a quotient of two integers from $1$ to~$n$.

\lead{Disconnected snapshots}The algorithm also works for disconnected snapshots, as long as $D$ is known and the number of edges in every $D$ consecutive rounds is
polynomial in~$n$. In step~1, each agent broadcasts its code for $D$ rounds
and adds up the numbers of messages from each class. The union of the snapshots of these rounds, with edges counted as often as they occur, is connected by the definition of $D$, and
the proof applies to it. A phase then takes $3D$ rounds.

\section{Floods of guessed length}\label{sec:verify}
A population bound $U$ is also a dynamic diameter bound, because a message that is always forwarded reaches at least one new
agent per round. With $D=U$, Theorem~\ref{t:ratio} yields $O(nU)$ rounds for \LF\given{U}. This is slow if $U$ is much larger
than $n$, as in Section~\ref{sec:metropolis}. Therefore the agents now guess a length for their floods. A flood that is too short may give wrong results, and we show how all agents learn that this has happened.

\subsection{Detecting a wrong result}
A \emph{trial} is a computation with a fixed number of rounds that all agents start in the same round. Let $s\ge1$ be the guessed
length of a flood. A \emph{reduction} is a flood of $s$ rounds that is meant to compute a fixed number of minima and maxima. We write $\OR$ for the maximum of
bits.

Each agent holds a \emph{failure flag}, which is
zero at the beginning of the trial. After each reduction there is a
\emph{comparison round}. Each agent broadcasts the result that it has obtained and sets its failure flag to one if some neighbor
reports a different result. An agent also sets its flag if its results do not
allow it to continue (for example, if a flood returns null although there are several groups), if a limit of the trial, such as a maximum number
of phases, is exceeded, or if it has no answer when the trial ends. The flag then remains one until the end of the trial. An agent that finishes early or cannot
continue broadcasts a fixed dummy message.

The next lemma shows that wrong results do not go unnoticed, because a connected graph has an edge between agents with different
results.
\begin{lem}[Verification by comparison]\label{l:checks}
Consider a trial in which each agent decides which reduction to perform next, and when, only from information common to all
agents and from the results of the earlier reductions. If no agent sets its failure flag, then every reduction gives the correct
result at every agent.
\end{lem}
\begin{proof}
Suppose that some reduction gives a wrong result, and consider the first one. All earlier results are correct and hence common to
all agents, so the agents perform this reduction together. Some agent obtains a wrong value for one of the computed minima and maxima, whereas an agent
that contributes the true value obtains it. Hence the agents do not all have the same result, and the snapshot of the comparison round
contains an edge between two agents with different results. Both of them set their failure flags, a contradiction.
\end{proof}
In~\cite{congested} and~\cite{bit}, a unique leader confirms the outcome of each flood. We need no leader.

\subsection{Frequencies with a population bound}
We apply this method to the algorithm of Section~\ref{sec:ratios}. For a guess $s$, a trial allows at most $s$ distinct inputs, $3s$
phases, and codes up to $4s$. It uses reductions of $s$ rounds, each followed by a comparison round, and always lasts $24s^2$ rounds.
This is sufficient, because $s+1$ reductions for the inputs and $3s$ phases with two reductions each take at most
$(s+1)^2+3s(1+2(s+1))\le24s^2$ rounds. Every message carries a tag that indicates its type, for example a code or an input. An agent that receives an unexpected type sets its
failure flag.

\begin{proof}[Proof of Theorem~\ref{t:loose}]
Suppose that $U$ is known. The first trial has $s=\lceil\sqrt U\rceil$. After each trial, the agents compute the $\OR$ of all failure flags by a flood of $U$ rounds, which is correct because $U\ge n$. If the result is zero, all agents output the frequencies
that they have computed. These are correct by Lemma~\ref{l:checks} and the proof of Theorem~\ref{t:ratio}. If the result is one, the
agents start a new trial with $2s$ in place of $s$.

If $s\ge n$, every flood is long enough, and by the proof of Theorem~\ref{t:ratio} no limit is exceeded. Hence such a trial
succeeds, and the last value of $s$ is at most $\max\{\lceil\sqrt U\rceil,2n\}$. Since $U\le s^2$, a trial and the flood after it take
$O(s^2)$ rounds. The values of $s$ double, so the total is dominated by the last trial and is $O(U+n^2)$. The messages are
logarithmic even if $U$ is very large, because all codes are at most $4s<4n$ if $s<n$, and at most $n$ if $s\ge n$.

Suppose now that the agents have no information about the network. They run the trials with $s=1,2,4,\ldots$ forever and omit the
floods of $U$ rounds. At the end of a trial, an agent replaces its previous output by the new one if its own failure flag is zero. Every trial with $s\ge n$ gives the correct output at every agent, and the first such trial ends within $O(n^2)$ rounds.
\end{proof}

\subsection{Spreading an alarm without a population bound}
In the proof above, the known bound $U$ ensured that all agents learn about a failure. The next lemma shows that
a bound on the number of agents that pass a test is sufficient, as explained in Section~\ref{ideas}. The idea appears in Lemma~6 of~\cite{km}, and in Lemma~4.1 and Section~5.3 of~\cite{bit}.

\begin{lem}[Alarm]\label{l:alarm}
Suppose that every agent performs a test in the same round and that at most $K$ agents pass, where $K$ is an integer known to all
agents. Each agent then starts with the bit one if it has failed and with the bit zero if it has passed, and the agents compute the
$\OR$ of these bits by a flood of $K$ rounds. If some agent has failed, all agents obtain one. If no agent has failed, all agents
obtain zero, and $n\le K$.
\end{lem}
\begin{proof}
If some agent has failed, at most $K$ agents start with zero. As long as such agents remain, at least one of them receives a one in each
round, because the snapshot is connected. If no agent has failed, all bits are zero, and all $n$ agents have passed.
\end{proof}

We call this flood the \emph{alarm}. Sections~\ref{sec:bit}, \ref{sec:metropolis}, and~\ref{sec:clipped} contain three algorithms for
population bounds, all of the following form. The agents run trials with the guesses $h=\ell,2\ell,4\ell,\ldots$. In a trial, each agent $v$ holds a nonnegative integer balance $x_v$, and there are no failure flags. The trial starts with a fixed number of
\emph{transfer rounds}, in which the agents exchange units of credit. Then agent $v$ passes the test if $x_v\ge H$, and the alarm of $K$ rounds follows. If all agents have
passed, they return $U=K$. Otherwise they discard all data of the trial and double $h$. The algorithms differ in the transfer rule
and in the integers $H$ and $K$, which are listed in Table~\ref{tab:param}.
\begin{table}[tb]
\centering\small
\caption{Parameters of a trial with guess $h$ in the three algorithms for population bounds, where $d_h=\min\{d,h\}$. We always put
$R=2H$. The total initial credit includes the reserves in Section~\ref{sec:metropolis}.}\label{tab:param}
\smallskip
\renewcommand{\arraystretch}{1.16}
\begin{tabular}{@{}lllllll@{}}
\toprule
Section & Message & $H$ & $K$ & Total credit & Transfer rounds & Result\\
\midrule
\ref{sec:bit} & One bit & $16h$ & $4h$ & $hR$ & $8h^2(14h+1)$ & $U<8n$\\
\ref{sec:metropolis} & Balance and degree & $128h^3$ & $2\ell h$ & $\ell hR$ & $96h^2+1$ & $U<4\ell n$\\
\ref{sec:clipped} & Truncated balance & $128h^2$ & $4h$ & $hR$ & $64h^2d_h$ & $U<8n$\\
\bottomrule
\end{tabular}
\end{table}

\section{A population bound with one-bit messages}\label{sec:bit}
This section proves Theorem~\ref{t:bound}. We describe one trial in Section~\ref{sec:trial}, and then we prove
the property~(P2) from Section~\ref{ideas} in Section~\ref{sec:safety} and the property~(P1) in
Section~\ref{sec:progress}.

\subsection{One trial}\label{sec:trial}
Fix a guess $h$, which is a multiple of $\ell$, and put $R=32h$, $H=16h$, and $K=4h$. Each agent $v$ holds a balance $x_v\in\{0,1,2,\ldots\}$, which we regard as a number of units of credit. We say that $v$
\emph{qualifies} when its balance reaches $H$ for the first time. At the beginning, each leader has $hR/\ell$ units and all other
agents have none. Thus the total credit is $hR$.

The transfer rounds are divided into $8h^2$ \emph{sweeps}. A sweep consists of $14h+1$ rounds, one for each integer
\emph{threshold} $\theta=H+h,H+h+1,\ldots,R-h$ in increasing order. In the round with threshold $\theta$, agent $v$ sends a one if
$x_v\ge\theta$ and a zero otherwise. In the first case we call it a \emph{sender} and in the second case a \emph{receiver}. On
each edge between a sender and a receiver, one unit of credit is to be transferred from the sender to the receiver. After the round, $v$ knows the numbers $p_1$ of ones and $p_0$ of zeros that it has received. It updates its balance as follows.
\begin{itemize}
\setlength{\itemsep}{0pt}\setlength{\topsep}{2pt}
\item A receiver adds $p_1$ to its balance. To keep the numbers small, a result above $R$ is replaced by $R$.
\item A sender with $p_0\le h$ subtracts $p_0$ from its balance.
\item A sender with $p_0>h$ keeps its balance and becomes \emph{inactive}. We say that it \emph{defaults}.
\end{itemize}
An inactive agent sends a zero in all remaining transfer rounds and does not change its balance any more. When an agent defaults,
its neighbors that are active receivers do not know this and still add one unit each. We call these units \emph{unpaid}. They
increase the total credit. Conversely, a unit that is paid to an inactive agent is lost. Figure~\ref{fig:credit}(a) shows one round.
After the last sweep, an agent passes the test if $x_v\ge H$, and the alarm of $K$ rounds follows. Algorithm~1 is the complete
procedure. There, $\ind[\cdot]$ is $1$ if the condition in brackets holds and $0$ otherwise.

\begin{figure}[t]
\centering
\begin{tikzpicture}[x=1cm,y=.8cm,>=stealth,font=\footnotesize]
% ---- panel (a)
\begin{scope}
\draw[slate,->] (0,0)--(0,4.5) node[above] {balance};
\draw[slate] (0,0)--(6.05,0);
\foreach \y/\l in {1.5/$H$,3.95/$R$} {\draw[slate,thick] (-.08,\y)--(6.05,\y); \node[left] at (-.08,\y) {\l};}
\foreach \y in {1.85,2.2,2.55,3.25,3.6} \draw[slate!55,densely dotted] (0,\y)--(6.05,\y);
\draw[teal,thick,dashed] (-.08,2.9)--(6.05,2.9); \node[left,teal] at (-.08,2.9) {$\theta$};
\foreach \x/\h/\b in {.75/4.2/1,1.95/3.4/1,3.15/2.35/0,4.35/1.7/0,5.55/.6/0}
 {\ifnum\b=1 \fill[teal!45] (\x-.24,0) rectangle (\x+.24,\h);\else \fill[slate!25] (\x-.24,0) rectangle (\x+.24,\h);\fi
  \draw[navy] (\x-.24,0) rectangle (\x+.24,\h); \node[navy] at (\x,.22) {\b};}
\draw[->,navy,thick] (2.2,3.05) to[bend left=22] node[above,pos=.55] {$1$} (3.15,2.42);
\draw[->,navy,thick] (2.2,2.75) to[bend left=30] node[above,pos=.7] {$1$} (4.35,1.77);
\node at (3,-.45) {(a) One round with threshold $\theta$};
\end{scope}
% ---- panel (b)
\begin{scope}[shift={(7.6,0)}]
\draw[teal,thick,rounded corners=8pt,fill=teal!6] (0,.35) rectangle (4.1,4.15);
\node[teal,anchor=north west] at (.1,4.1) {$S$: first $K$ to qualify};
\foreach \n/\x/\y in {b/1.6/3.0,c/3.4/2.4,e/.9/1.25,f/2.7/1.6}
 \node[circle,draw=navy,fill=teal!35,inner sep=2.3pt] (\n) at (\x,\y) {};
\foreach \n/\x/\y in {u/5.4/3.4,v/5.9/2.2,w/5.3/1.0}
 \node[circle,draw=navy,fill=slate!20,inner sep=2.3pt] (\n) at (\x,\y) {};
\draw[->,navy,thick] (b)--(c);
\draw[->,red!70!black,thick,densely dashed] (e)--(b);
\draw[->,red!70!black,thick,densely dashed] (e)--(f);
\draw[->,red!70!black,thick,densely dashed] (e)--(c);
\draw[->,navy,thick] (c)--(u);
\draw[->,red!70!black,thick,densely dashed] (e)--(w);
\draw[slate,->] (v)--(4.2,2.0);
\node[slate,font=\normalsize] at (4.72,2.07) {$\times$};
\node at (3,-.45) {(b) Credit until $S$ is complete};
\end{scope}
\end{tikzpicture}
\caption{Credit transfers in Algorithm~1. (a)~Each bar is the balance of
an agent, and the number in the bar is the bit that the agent sends. The
second agent gives one unit to each of its two neighbors that send a zero,
and the first agent has no such neighbor. Dotted lines are other
thresholds. (b)~The arrows show transfers from different rounds for $h=1$
and $K=4$. Solid arrows are paid units, and dashed arrows are unpaid units.
Before the set $S$ of the first $K$ qualifying agents is complete, no agent
outside $S$ gives a unit (crossed arrow), and each agent of $S$ gives at
most one unpaid unit to each other agent of~$S$.}\label{fig:credit}
\end{figure}
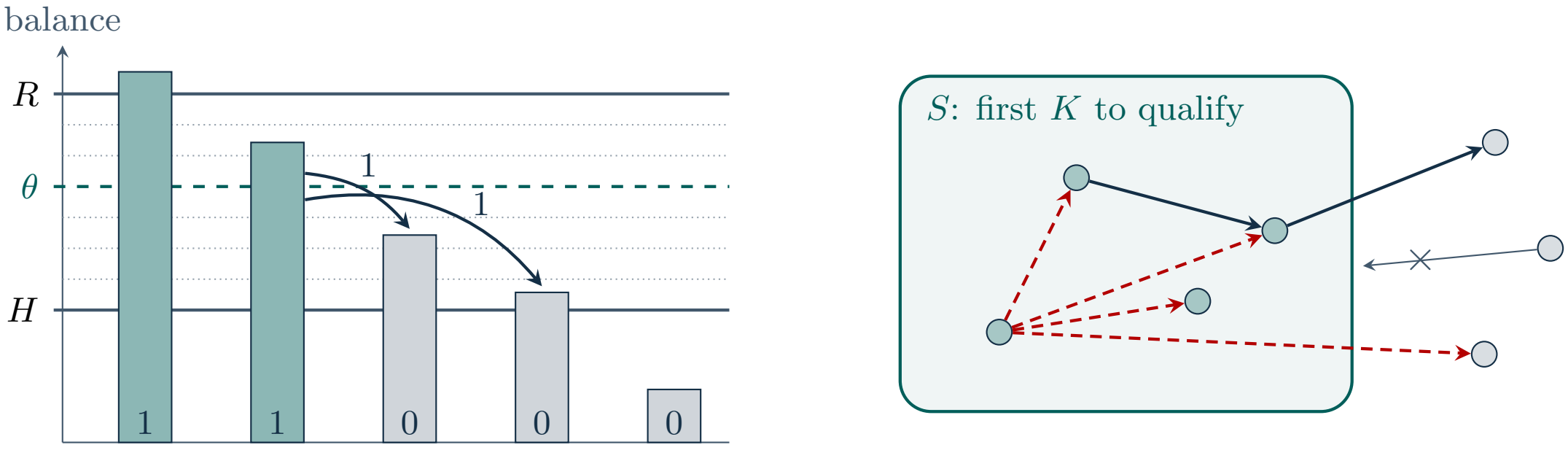
\begin{figure}[t]
\algo{1}{Population bound with one-bit messages. Every agent executes this code.}
\pl{1}{$h\gets\ell$.}
\pl{2}{\kw{repeat}}
\pl{3}{\quad $R\gets32h$, $H\gets16h$, $K\gets4h$.}
\pl{4}{\quad $\mathit{active}\gets\mathsf{true}$. Set $x\gets hR/\ell$ for a leader and $x\gets0$ otherwise.}
\pl{5}{\quad \kw{for} $j=1,\ldots,8h^2$ \kw{do}\hfill\textit{(sweeps)}}
\pl{6}{\qquad \kw{for} $\theta=H+h,\ldots,R-h$ \kw{do}\hfill\textit{(one round for each threshold)}}
\pl{7}{\qquad\quad $\mathit{bit}\gets\ind[\mathit{active}\ \text{and}\ x\ge\theta]$.}
\pl{8}{\qquad\quad Broadcast $\mathit{bit}$. Let $p_1$ and $p_0$ be the numbers of ones and zeros received.}
\pl{9}{\qquad\quad \kw{if} $\mathit{active}$ and $\mathit{bit}=0$ \kw{then} $x\gets\min\{R,x+p_1\}$.}
\pl{10}{\qquad\quad \kw{if} $\mathit{bit}=1$ and $p_0\le h$ \kw{then} $x\gets x-p_0$.}
\pl{11}{\qquad\quad \kw{if} $\mathit{bit}=1$ and $p_0>h$ \kw{then} $\mathit{active}\gets\mathsf{false}$.}
\pl{12}{\quad Compute the $\OR$ of the bits $\ind[x<H]$ by a flood of $K$ rounds.\hfill\textit{(alarm)}}
\pl{13}{\quad \kw{if} the result is zero \kw{then return} $K$.}
\pl{14}{\quad $h\gets2h$.}
\donealgo
\end{figure}

\begin{example}[Unpaid units]
Let $h=\ell=1$, so $R=32$, $H=16$, and $K=4$. Suppose that all snapshots are the same star with $n\ge3$ agents and the leader at the center. In the first round, the leader has $32$
units and sends a one. It receives $n-1>h$ zeros, so it defaults and keeps its $32$ units. Each of the $n-1$ leaves adds one unit. The total
credit is now $n+31$, which is not bounded by any function of $h$. From now on nobody sends a one, so
every leaf keeps a balance of $1<H$ and fails the test.
\end{example}

\subsection{Few agents pass the test}\label{sec:safety}
\begin{lem}[The first agents to qualify]\label{l:cap}
In every trial of Algorithm~1, fewer than $K$ agents ever qualify. This holds for every value of $n$.
\end{lem}
\begin{proof}
A qualified agent keeps a balance of at least $H$ until the end of the trial. Indeed, a sender that pays has at least $\theta-h\ge H$
units left, and all other updates leave the balance unchanged,
increase it, or set it to $R$. Hence exactly the qualified agents pass the test.

Suppose that at least $K$ agents qualify. Let $t$ be the first round after which at least $K$ agents have qualified. Such a round
exists because only the $\ell\le h<K$ leaders are qualified at the beginning. Let $S$ be the set of the first $K$ agents that qualify,
where ties are broken arbitrarily. Every sender in a round up to $t$ was already qualified
before that round, because all thresholds are larger than $H$. Before round $t$, fewer
than $K$ agents were qualified, and all of them belong to $S$. Hence all senders up to round $t$ belong to $S$.

We bound the credit of $S$ after round $t$ (see Figure~\ref{fig:credit}(b)). At the beginning it is at most $hR$. No unit enters $S$
from outside, because all senders belong to $S$. A paid unit does not increase the credit of $S$. When an agent of $S$ defaults,
each other agent of $S$ gains at most one unpaid unit from it, because the graph is simple. Each agent defaults at most once. Hence at most
$K^2$ unpaid units are added. After round $t$, all $K$ agents of $S$ have at least $H$ units, and therefore
\[
           64h^2=KH\le\sum_{v\in S}x_v\le hR+K^2=48h^2 .
\]
This is a contradiction.
\end{proof}

\subsection{All agents pass if the guess is large enough}\label{sec:progress}
In this subsection we assume $h\ge n$. Then every degree is at most $n-1<h$, so no agent defaults. A receiver has less than $\theta\le R-h$
units and gains less than $h$ units, so no balance is replaced by $R$. Hence the total credit is always $hR\ge nR$,
and some agent always has at least $R$ units.

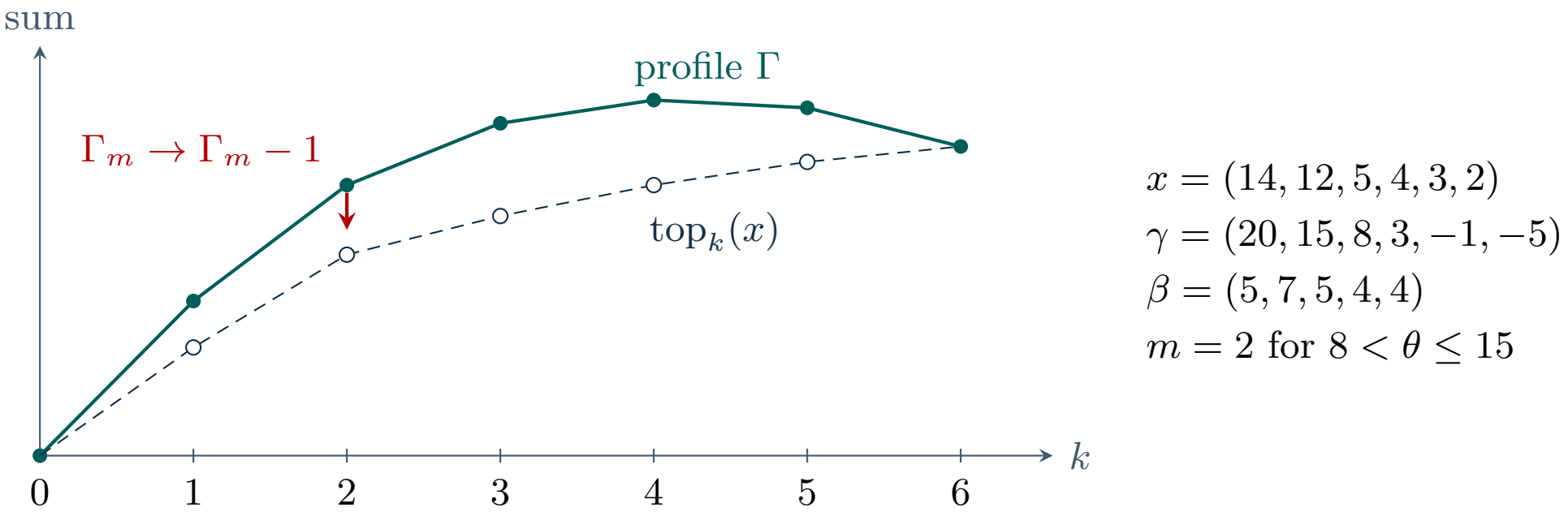
\begin{figure}[htbp]
\centering
\begin{tikzpicture}[x=1.25cm,y=.063cm,>=stealth,font=\footnotesize]
\draw[slate,->] (0,0)--(6.6,0) node[right] {$k$};
\draw[slate,->] (0,0)--(0,53) node[above] {sum};
\foreach \k in {0,...,6} {\draw[slate] (\k,.9)--(\k,-.9); \node[below] at (\k,-1) {$\k$};}
\draw[teal,thick] (0,0)--(1,20)--(2,35)--(3,43)--(4,46)--(5,45)--(6,40);
\foreach \k/\y in {0/0,1/20,2/35,3/43,4/46,5/45,6/40} \fill[teal] (\k,\y) circle (1.7pt);
\draw[navy,densely dashed] (0,0)--(1,14)--(2,26)--(3,31)--(4,35)--(5,38)--(6,40);
\foreach \k/\y in {1/14,2/26,3/31,4/35,5/38} \draw[navy,fill=white] (\k,\y) circle (1.7pt);
\draw[red!70!black,thick,->] (2,34)--(2,29.2);
\node[red!70!black,anchor=east] at (1.95,39.5) {$\Gamma_m\to\Gamma_m-1$};
\node[teal] at (4.35,50) {profile $\Gamma$};
\node[navy] at (4.4,29) {$\topk_k(x)$};
\node[anchor=west,align=left] at (7.1,25) {$x=(14,12,5,4,3,2)$\\[2pt]
 $\gamma=(20,15,8,3,-1,-5)$\\[2pt] $\beta=(5,7,5,4,4)$\\[2pt] $m=2$ for $8<\theta\le15$};
\end{tikzpicture}
\caption{A balance vector $x$ of $n=6$ agents and a profile $\Gamma$ that dominates it. For readability, the numbers are much smaller than in a real trial. The
total credit is $40$ here, whereas Algorithm~1 with $h\ge n=6$ uses
$hR=32h^2\ge1152$ units. For every threshold with $\gamma_3=8<\theta\le15=\gamma_2$, the
index in Lemma~\ref{l:lower} is $m=2$. Since $\beta_2=7\ge6$, the lemma allows us to decrease
$\Gamma_2$ by one.}\label{fig:profile}
\end{figure}

We have to show that all agents qualify during the $8h^2$ sweeps. A single round can make the balances less even, because a sender slightly above $\theta$ may give units to many receivers and fall
far below $\theta$, while some of these receivers rise above $\theta$. We therefore do not compare single balances but sums of the largest
balances. For a balance vector $x=(x_v)_{v\in V}$ of nonnegative integers and $0\le k\le n$, let
\[
 \topk_k(x)=\max\Bigl\{\sum_{v\in Q}x_v : Q\subseteq V,\ |Q|=k\Bigr\}
\]
be the sum of the $k$ largest balances. We bound these sums from above by a strictly concave function of $k$. Formally, a
\emph{profile} is a function $\Gamma\colon\{0,\ldots,n\}\to\mathbb Z$ with $\Gamma_0=0$. Its increments and gaps are
\[
 \gamma_k=\Gamma_k-\Gamma_{k-1}\quad(1\le k\le n),\qquad
 \beta_k=\gamma_k-\gamma_{k+1}\quad(1\le k\le n-1).
\]
We say that $\Gamma$ \emph{dominates} $x$ if
\begin{equation}\label{eq:dominate}
 \topk_k(x)\le\Gamma_k\ \ (0\le k\le n),\qquad \topk_n(x)=\Gamma_n,\qquad
 \beta_k\ge4\ \ (1\le k\le n-1).
\end{equation}
The last condition makes $\Gamma$ strictly concave. The constant $4$ is used in the proof of Lemma~\ref{l:step}. Figure~\ref{fig:profile} gives an example. The smaller the values $\Gamma_1,\ldots,\Gamma_{n-1}$ of a dominating profile are,
the more evenly the credit is spread. We start with a profile that dominates the initial balances and update it after every round. We show that the sum $\Gamma_1+\cdots+\Gamma_{n-1}$, which is never negative, decreases during every sweep after which some agent is still
not qualified.

The first lemma states that a profile that dominates the balances before a round also dominates them after the round. Moreover, it shows that one of the inequalities in~\eqref{eq:dominate} is then strict, namely the one whose index is the number of senders.
\begin{lem}[One round preserves domination]\label{l:step}
Assume $h\ge n$. Let $\Gamma$ be a profile that dominates the balance vector $x$ before a round with
threshold $\theta$, and let $x'$ be the balance vector after this round. Let $T=\{v\in V:x_v\ge\theta\}$ be the set of senders.
\begin{enumerate}
\setlength{\itemsep}{1pt}\setlength{\topsep}{1pt}
\item[(i)] The profile $\Gamma$ dominates $x'$.
\item[(ii)] If $1\le |T|\le n-1$, then $\topk_{|T|}(x')\le\Gamma_{|T|}-1$.
\end{enumerate}
\end{lem}
\begin{proof}
The total credit does not change, so $\topk_n(x')=\topk_n(x)=\Gamma_n$. Let $Q\subseteq V$ be a set of
$k$ agents. We have to bound the credit of $Q$ after the round. Let $a=|Q\setminus T|$ be the number of
receivers in $Q$, and let $b=|T\setminus Q|$ be the number of senders outside $Q$. Credit enters $Q$ only
along edges between these two sets. As the graph is simple, at most $ab$ units enter $Q$.

\emph{Case $ab=0$.} No credit enters $Q$, so
$\sum_{v\in Q}x'_v\le\sum_{v\in Q}x_v\le\Gamma_k$. This suffices for~(i). For~(ii), let $k=|T|$. Then $|Q|=|T|$ implies $a=b$, hence $a=b=0$ and $Q=T$. Since $1\le|T|\le n-1$ and the graph is connected, some
edge joins $T$ to its complement. At least one unit leaves $T$ along this edge, so $\sum_{v\in Q}x'_v\le\Gamma_k-1$.

\emph{Case $a,b\ge1$.} We show that the credit of $Q$ before the round is so far below $\Gamma_k$ that a
gain of $ab$ units is harmless. The $a$ agents of $Q\setminus T$ have less than $\theta$ units each. Removing
them from $Q$ leaves a set of $k-a$ agents. The $b$ agents of $T\setminus Q$ have at least $\theta$ units
each. Adding them to $Q$ gives a set of $k+b$ agents. Since $\Gamma$ dominates $x$, we obtain
\[
 \sum_{v\in Q}x_v\le\Gamma_{k-a}+a\theta,\qquad
 \sum_{v\in Q}x_v\le\Gamma_{k+b}-b\theta .
\]
We eliminate $\theta$ by adding $b$ times the first inequality and $a$ times the
second. Since all gaps are at least $4$, we have $\gamma_{k-i}\ge\gamma_k+4i$ and
$\gamma_{k+i}\le\gamma_k-4i$ for $i\ge0$, whenever the indices lie in
$\{1,\ldots,n\}$. Summation gives
\[
 \Gamma_{k-a}\le\Gamma_k-a\gamma_k-2a(a-1),\qquad
 \Gamma_{k+b}\le\Gamma_k+b\gamma_k-2b(b+1).
\]
Therefore
\[
 (a+b)\sum_{v\in Q}x_v\le b\,\Gamma_{k-a}+a\,\Gamma_{k+b}
 \le(a+b)\Gamma_k-2ab(a+b),
\]
that is, $\sum_{v\in Q}x_v\le\Gamma_k-2ab$. At most $ab$ units enter $Q$, so
$\sum_{v\in Q}x'_v\le\Gamma_k-ab\le\Gamma_k-1$. Both claims follow.
\end{proof}

We want to use the strict inequality in~(ii) to decrease one value of the profile. If $\Gamma_m$ is decreased by one, the gap $\beta_m$ decreases
by two, so it must have been at least $6$. The next lemma determines a suitable index $m$ from $\Gamma$ and $\theta$ alone. This index may
differ from the number of senders. In that case the inequality with index $m$ is strict already before the round.
\begin{lem}[Decreasing the profile]\label{l:lower}
Assume $h\ge n$. Let $\Gamma$ dominate the balance vector $x$ before a round with threshold $\theta$, where
$\gamma_n<\theta\le\gamma_1$. Let $m$ be the unique index with $\gamma_{m+1}<\theta\le\gamma_m$. If
$\beta_m\ge6$, then the profile obtained from $\Gamma$ by replacing $\Gamma_m$ by $\Gamma_m-1$ dominates the balance vector $x'$ after the round.
\end{lem}
\begin{proof}
Let $\Gamma'$ be the new profile. Its gap at $m$ is $\beta_m-2\ge4$, the gaps at $m-1$ and $m+1$ are larger by
one than those of $\Gamma$, and the other gaps are the same. Let $T$ be the set of senders. If $|T|=m$, the claim
follows from Lemma~\ref{l:step}. Otherwise we show that $\Gamma'$ dominates $x$ already before the round. Let
$x_{(1)}\ge\cdots\ge x_{(n)}$ be the balances in decreasing order. If $|T|<m$, then $x_{(m)}\le\theta-1\le\gamma_m-1$, so
\[
 \topk_m(x)=\topk_{m-1}(x)+x_{(m)}\le\Gamma_{m-1}+\gamma_m-1=\Gamma_m-1 .
\]
If $|T|>m$, then $x_{(m+1)}\ge\theta\ge\gamma_{m+1}+1$, so
\[
 \topk_m(x)=\topk_{m+1}(x)-x_{(m+1)}\le\Gamma_{m+1}-\gamma_{m+1}-1=\Gamma_m-1 .
\]
In both cases $\Gamma'$ dominates $x$. By Lemma~\ref{l:step}(i), applied to
$\Gamma'$, it also dominates $x'$.
\end{proof}

We now count how often the profile can be decreased during a sweep.
\begin{lem}[Progress in one sweep]\label{l:sweep}
Assume $h\ge n\ge2$. Let $\Gamma$ dominate the balance vector at the beginning of a sweep, and suppose that some
agent has fewer than $H$ units at the end of the sweep. Then the balance vector at the end of the sweep is
dominated by a profile $\Gamma'$ with
$\sum_{k=1}^{n-1}\Gamma'_k<\sum_{k=1}^{n-1}\Gamma_k-\frac92h$.
\end{lem}
\begin{proof}
A qualified agent remains qualified, so some agent has fewer than $H$ units during the whole sweep. We update the
profile after every round. Before each round, the current profile $\Gamma$ and the balance vector $x$ satisfy
\[
 \gamma_1=\Gamma_1\ge\topk_1(x)\ge R>\theta,\qquad
 \gamma_n=\Gamma_n-\Gamma_{n-1}\le\topk_n(x)-\topk_{n-1}(x)=\min_{v\in V}x_v<H<\theta .
\]
Hence there is an index $m$ as in Lemma~\ref{l:lower}. If $\beta_m\ge6$, we replace $\Gamma_m$ by $\Gamma_m-1$ and
call the round \emph{productive}. Otherwise we do not change the profile. By Lemmas~\ref{l:step}
and~\ref{l:lower}, the profile dominates the balances after every round. Let $P$ be the number of productive
rounds of the sweep. Then the sum $\sum_{k=1}^{n-1}\Gamma_k$ decreases by exactly $P$.

It remains to bound the number of unproductive rounds. The idea is that $\theta$ lies close to one of the numbers
$\gamma_1,\ldots,\gamma_{n-1}$ in every such round. Since $\theta$ increases in every round, it stays close to a
fixed $\gamma_k$ only for a short time, unless $\gamma_k$ increases as well. In detail, $\beta_m\le5$ and
$\theta\ge\gamma_{m+1}+1$ give $\theta\ge\gamma_m-4$, so $0\le\gamma_m-\theta\le4$ in an unproductive round.
Fix $k\in\{1,\ldots,n-1\}$ and consider the rounds of the sweep in which the current values satisfy $0\le\gamma_k-\theta\le4$. The threshold
increases by one from each round to the next. The number $\gamma_k=\Gamma_k-\Gamma_{k-1}$ increases only when
$\Gamma_{k-1}$ is decreased, and then by one. Let $u_k$ be the number of productive rounds in which this happens.
Suppose that the last round under consideration takes place $i$ rounds after the first one. Between these two rounds,
$\gamma_k-\theta$ decreases by at least $i-u_k$ and by at most $4$. Thus $i\le4+u_k$, and at most $5+u_k$ rounds are
under consideration for this $k$. As $\sum_{k=1}^{n-1}u_k\le P$, there are at most $5(n-1)+P$ unproductive rounds.
The sweep has $14h+1$ rounds, so $14h+1\le 5(n-1)+2P$. With $n\le h$ we obtain
\[
 P\ge\tfrac12\bigl(14h+1-5(h-1)\bigr)>\tfrac92h . \qedhere
\]
\end{proof}

\begin{lem}[All agents qualify]\label{l:live}
If $h\ge n$, all agents qualify during the $8h^2$ sweeps.
\end{lem}
\begin{proof}
If $n=1$, the only agent is a leader and is qualified at the beginning. Let $n\ge2$, and let $x^0$ be the initial
balance vector. The profile $\Gamma_k=\topk_k(x^0)+2k(n-k)$ dominates $x^0$, since its gap at $k$ is $x^0_{(k)}-x^0_{(k+1)}+4\ge4$. Since
$\topk_k(x^0)\le hR$, its sum satisfies
\[
 \sum_{k=1}^{n-1}\Gamma_k\le(n-1)hR+\frac{n(n^2-1)}3<33h^3 .
\]
Suppose that some agent is not qualified after all sweeps. Then Lemma~\ref{l:sweep} applies to each sweep, and the
sum decreases by more than $8h^2\cdot\frac92h=36h^3$ in total. It would become negative, whereas the values of a dominating profile are nonnegative.
\end{proof}

\begin{proof}[Proof of Theorem~\ref{t:bound}]
By Lemma~\ref{l:cap}, fewer than $K$ agents pass the test in each trial. Lemma~\ref{l:alarm} shows that all agents
reach the same decision after the alarm, and that $n\le K$ if they return $K$. By Lemma~\ref{l:live}, a trial with
$h\ge n$ succeeds. Since $\ell\le n$, the last guess satisfies $h<2n$, and $U=4h<8n$. A trial takes $8h^2(14h+1)+4h$ rounds.
As the guesses double, all trials together take $O(n^3)$ rounds. All balances, numbers of neighbors, and round
counters are bounded by polynomials in $n$, so $O(\log(n+1))$ bits of working memory suffice.
\end{proof}
\section{Exact counting and input reconstruction}\label{sec:cut}
This section proves Theorem~\ref{t:bitexact} and Corollary~\ref{c:universal}. After Algorithm~1, all
agents know a population bound $U<8n$. They can then run the algorithm of Blanc, Di Luna, and Viglietta for
\OBC\given{U} (Corollary~5.9 in~\cite{bit}) in $O(n^3\log(n+1))$ rounds, which proves the first bound of Theorem~\ref{t:bitexact}. After counting, Theorem~5.8
and Lemma~7.1 in~\cite{bit}, applied with $U=n$, yield the first bound of Corollary~\ref{c:universal}. We describe a variant of these algorithms with two advantages. It has a smaller logarithmic factor if a degree bound is known. Moreover, its cost depends on $U$ only through an additive term, as in~\cite[Section~7.1]{bit} for $\ell=1$, but with one logarithmic factor
less. Lemma~\ref{l:looseone} shows this for arbitrary~$U$.

\subsection{Equations from cuts}
As in Section~5 of~\cite{bit}, the agents maintain a partition of $V$ into classes and collect linear
equations for the sizes of the classes. To find an equation, they divide the classes into two sides, which is called a \emph{cut}. The edges between the two sides
can be counted from either side. If all
agents of the same class have the same number of neighbors on the other side, the two counts yield a linear
equation. Otherwise some class can be split. Blanc, Di Luna, and Viglietta~\cite{bit} determine all numbers of neighbors that occur in each class. We only test whether the agents of a class disagree in some binary
digit of this number.

Fix a guess $s\ge1$ for $n$, and let $L(s)=\lceil\log(s+1)\rceil$ be the number of binary digits needed for
the integers $0,\ldots,s$. A \emph{checked OR} is an $\OR$ computed by a flood of $s$ rounds and followed by a
comparison round, as in Section~\ref{sec:verify}. We first assume that every checked OR is correct and that no
limit of the trial is exceeded. The first checked OR tests whether some agent is not a leader. If there is no
such agent, then $n=\ell$. Otherwise there are two initial classes, the set of leaders and the set of all other
agents.

Let $C_1,\ldots,C_m$ be the current classes. Each agent knows the index of its own class, and all agents know
which classes consist of leaders. The agents also hold a common rational matrix $A$ with $m$ columns. It has no
rows at the beginning. Each row is an equation satisfied by the unknown sizes of the classes. In other words, the vector $c=(|C_1|,\ldots,|C_m|)^\top$ belongs to
$\ker A$.

As long as $\dim\ker A>1$, the agents repeat the following iteration. We call the whole computation the \emph{cut procedure}. There is a vector $z\in\ker A$ with a positive and a negative entry. All agents
compute the same vector $z$. They bring $A$ to reduced row echelon form, set the first two free variables to $1$
and $-1$ and the other free variables to $0$, and solve for the remaining variables. One side of the cut
consists of the classes $C_j$ with $z_j>0$, and the other side of the classes with $z_j\le0$. This local computation is polynomial in $n$, whereas the search for a cut in~\cite{bit} tests every subset of the classes by a linear program.

Algorithm~2 describes the rest of the iteration. The number $\kappa_v$ is the number of neighbors of $v$ on the other side of
the cut. If no class is split, all agents $v\in C_j$ have the same value of $\kappa_v$, which we denote by $k_j$.
The bits computed in line~4 provide its digits. Counting the edges of the cut from both sides shows that $y=c$ is a
solution of the equation
\begin{equation}\label{eq:cut}
      \sum_{j:z_j>0}k_j y_j-\sum_{j:z_j\le0}k_j y_j=0
\end{equation}
in the unknowns $y_1,\ldots,y_m$. Only the bits of line~1 and of the checked ORs are transmitted.

For example, let $n=3$ and $\ell=1$, so that $C_1$ contains the leader and $C_2$ the two other agents. If the snapshot is a path with the
leader in the middle, then $k_1=2$ and $k_2=1$. The equation $2y_1-y_2=0$ shows that $C_2$ is twice as large as $C_1$. If the leader is an
endpoint of the path, the two agents of $C_2$ have $\kappa_v=1$ and $\kappa_v=0$, and $C_2$ is split.
\begin{figure}[t]
\algo{2}{One iteration of the cut procedure. Binary digits are numbered from zero.}
\pl{1}{Each agent $v\in C_j$ broadcasts $\ind[z_j>0]$.}
\pl{2}{Let $\kappa_v$ be the number of received bits that differ from the sent bit. If $\kappa_v\ge s$, set the failure flag.}
\pl{3}{\kw{for} $j=1,\ldots,m$, $i=0,\ldots,L(s)-1$, and $b=0,1$ \kw{do}}
\pl{4}{\quad Compute $\omega_{jib}$ by a checked OR of the bits
$\ind[v\in C_j\text{ and digit }i\text{ of }\kappa_v\text{ equals }b]$.}
\pl{5}{\kw{if} $\omega_{ji0}=\omega_{ji1}=1$ for some pair $(j,i)$ \kw{then}}
\pl{6}{\quad Take the lexicographically first such pair, and split $C_j$ according to digit $i$ of $\kappa_v$.}
\pl{7}{\quad Agents with digit $0$ keep the index $j$. Agents with
digit $1$ form the new class $C_{m+1}$.}
\pl{8}{\quad Append a copy of column $j$ to $A$.}
\pl{9}{\kw{else} determine the common value $k_j$ of $\kappa_v$ for each class $C_j$, and append the
row~\eqref{eq:cut} to $A$.}
\donealgo
\end{figure}

\begin{lem}[Progress of the cut procedure]\label{l:rank}
Suppose that all checked ORs are correct and that no limit is exceeded. Then each iteration of Algorithm~2
preserves the property $c\in\ker A$. It increases exactly one of the numbers $m$ and
$\operatorname{rank}A$, and it increases this number by one. After fewer than $2n$ iterations, $\ker A$ has
dimension one.
\end{lem}
\begin{proof}
Suppose that a class is split. Both parts are nonempty. In every old equation, the size of the old class has to be
replaced by the sum of the sizes of the two parts. The copy of the column has this effect, and it does not change
the rank.

Suppose that no class is split, and let
$\alpha$ be the new row. Then $\alpha c=0$, as we have seen. Both sides of the cut
contain agents, so at least one edge crosses the cut, and $k_j>0$ for some $j$ with $z_j>0$. Hence
\[
  \alpha z=\sum_{j:z_j>0}k_jz_j-\sum_{j:z_j\le0}k_jz_j>0 ,
\]
because the first sum is positive and the second one is not. Since $Az=0$, the row $\alpha$ is linearly independent of the rows of $A$.

There are at most $n$ classes, and the rank is smaller than the number of classes because $c\ne0$ remains in the
kernel. Hence there are at most $n-1$ splits and at most $n-1$
other iterations.
\end{proof}

When $\ker A$ has dimension one, it consists of the multiples of $c$. The agents take a nonzero vector of
$\ker A$ and divide it by the sum of its entries. The result is $c/n$. The sum of its entries over the
classes of leaders is $\rho=\ell/n$, and the agents obtain $n=\ell/\rho$.

\subsection{Large population bounds}
\begin{lem}\label{l:looseone}
The problem \OBC\given{U} can be solved in $O(U+n^3\log(n+1))$ rounds.
\end{lem}
\begin{proof}
As in the proof of Theorem~\ref{t:loose}, the agents run trials with increasing guesses $s$, and after each trial they
compute the $\OR$ of the failure flags by a flood of $U$ rounds. Put $\Pi(s)=s^3L(s)$. The first guess is the smallest
positive integer $s$ with $\Pi(s)\ge U$. After each failure the guess is doubled. A trial allows at most $s$ classes and
$2s$ iterations. An iteration needs one round for line~1 and two checked ORs for each class and each digit. Together with
the first checked OR, this takes at most
\[
           (s+1)+2s\bigl(1+2sL(s)(s+1)\bigr)\le12\Pi(s)
\]
rounds. Every trial therefore lasts $12\Pi(s)$ rounds. The failure flags are used as in Section~\ref{sec:verify}. In
particular, an agent sets its flag if some digit of a number $k_j$ is missing, if $\kappa_v\ge s$, or if the final division
does not give a positive integer $n$. An agent that stops early sends zeros.

The flood of $U$ rounds is correct because $U\ge n$. Suppose that it returns zero. The common matrix and the common list
of classes determine the cut, the order of the checked ORs, and the end of the computation. The class of an agent and its
number $\kappa_v$ influence only the bits that it contributes. Hence Lemma~\ref{l:checks} applies and shows that all
checked ORs are correct. By Lemma~\ref{l:rank}, the agents have computed $n$. If $s\ge n$, all floods are long enough,
$\kappa_v<s$ for all $v$, and no limit is exceeded, so the trial succeeds.

For $s>1$ we have $s\le2(s-1)$ and $L(s)\le2L(s-1)$, hence $\Pi(s)\le16\,\Pi(s-1)$. Therefore the first trial takes $O(U)$ rounds. Doubling
$s$ multiplies $\Pi(s)$ by a factor between $8$ and $16$. Hence the last trial takes $O(U+\Pi(n))$ rounds and dominates the sum. The flood after a trial takes only $U\le\Pi(s)$ rounds.
\end{proof}

\begin{proof}[Proof of Theorem~\ref{t:bitexact}]
After Algorithm~1, the agents run a single trial with $s=U$. It succeeds because $U\ge n$, and it takes
$O(n^3\log(n+1))$ rounds because $U<8n$. If a degree bound $\Delta$ is known, then $\kappa_v\le\min\{\Delta,s\}$. Hence
$L(\min\{\Delta,s\})$ digits are sufficient in line~3 of Algorithm~2, and the trial takes
$O(n^3\log(\min\{\Delta,n\}+1))$ rounds. The $O(n^3)$ rounds of Algorithm~1 do not change these bounds. All agents stop in the same round.
\end{proof}

\subsection{Reconstructing the input multiset}\label{sec:trie}
We now prove Corollary~\ref{c:universal}. The agents first compute $n$. From then on, an $\OR$ takes $n$ rounds. Next, they
find the distinct inputs. Let $\sigma_v$ be the binary expansion of $2\lambda_v+b_v$, that is, the binary expansion of the input of $v$ followed by the bit $b_v$. Let $\mathcal T$ be the set of all strings $\sigma_v$, and let $q'$ be the number of its
elements. The prefixes of the strings in $\mathcal T$ form a binary tree whose root is the empty string. The agents traverse
this tree in depth-first order and visit the extension by $0$ before the extension by $1$. At each prefix they compute three
ORs. These tell them whether the prefix itself belongs to $\mathcal T$, and whether its extension by $0$ and its extension
by $1$ are prefixes of strings in $\mathcal T$. If $|\sigma|$ denotes the length of $\sigma$, the number of visited prefixes is at most $1+\sum_{\sigma\in\mathcal T}|\sigma|\le 1+q'(\B+1)$. The agents notice the end of the traversal without knowing $\B$.

Then the agents repeat the cut procedure with $s=n$, an empty matrix, and one initial class for each string in $\mathcal T$.
The proof of Lemma~\ref{l:rank} holds for every initial partition into nonempty classes. When a class is split, both parts
keep its string. At the end, the agents know the sizes of all classes. They delete the last bit of each
string and add the sizes of classes with the same input. The result is $\mathcal M$.

Let $\Dmin=\min\{\Delta,n\}$ if $\Delta$ is known, and $\Dmin=n$ otherwise. The cut procedure uses $L(\Dmin)$ digits and
takes $O(n^3\log(\Dmin+1))$ rounds. Together with the computation of $n$ and the traversal, the number of rounds is
\begin{equation}\label{eq:sparse}
                     O(n^3\log(\Dmin+1)+nq'\B).
\end{equation}
\begin{proof}[Proof of Corollary~\ref{c:universal}]
All agents obtain $\mathcal M$ in the same round and then evaluate the desired function locally, as in Proposition~2.1
of~\cite{full}. Both bounds follow from~\eqref{eq:sparse} and $q'\le n$.
\end{proof}

\lead{Comparison with a lower bound}
Suppose that all inputs belong to $\{1,\ldots,N\}$ with $N\ge2n$. By Theorem~3.1 of~\cite{bit}, \OBM{} requires
$\Omega(n^2\log(N/n)/\log n)$ rounds, even if the agents know $n$ and $N$ and every snapshot is a cycle. Our upper bound is $O(n^3\log(n+1)+n^2\log N)$. If $\log N\ge n\log(n+1)$, or if $\log N\ge n$ and $\Delta=2$ is known, the two bounds differ by a factor $O(\log n)$.

\section{Logarithmic messages with known degrees}\label{sec:metropolis}
This section proves Theorem~\ref{t:degree}. By Theorem~\ref{t:loose}, it is sufficient to compute a population bound
$U=O(n^2)$ in $O(n^2)$ rounds. The agents again transfer credit in trials. Since each agent knows its degree before it sends,
it can broadcast its balance and its degree. Both endpoints of an edge then know the same two pairs of numbers and can agree on
the amount transferred along the edge. Hence unpaid transfers do not occur. We use the Lazy Metropolis rule, which is given by the numbers $w_{uv}$ below, with all amounts rounded down to integers. For this rule on connected graphs that change over time, Charron-Bost~\cite{metropolis} proves that the deviation of the balances from their average
decreases in the long run by a factor of at most $1-1/(8n^2)$ per round. We adapt a
part of her proof to our process, in which the balance of each leader is restored after every round.

\subsection{One trial}
The guesses are $h=\ell,2\ell,4\ell,\ldots$. Put $R=256h^3$, $H=R/2$, and $K=2\ell h$. At the beginning of a trial, each
leader has the balance $R$ and a separate reserve of $(h-1)R$ units. All other agents have balance zero and no reserve. A
trial has $96h^2+1$ transfer rounds. In each of them, agent $v$ broadcasts its balance $x_v$ and its current degree
$\deg(v)$, where we omit the round from the notation. For each edge $uv$ let
\[
 w_{uv}=\frac{1}{2\max\{\deg(u),\deg(v)\}},\qquad
             p_{uv}=\left\lfloor w_{uv}|x_u-x_v|\right\rfloor .
\]
The endpoint with the larger balance gives $p_{uv}$ units to the other endpoint. All transfers are simultaneous. Then each
leader adds units from its reserve to its balance until the balance is $R$ or the reserve is empty. Every agent can compute
its new balance from the received multiset. The test $x_v\ge H$ and the alarm of $K$ rounds follow, and they return $U=K$ if all have passed.

We show that at most $K$ agents pass, for every value of $n$. The weights $w_{uv}$ of the edges at an agent $v$ have sum at
most $1/2$. If all balances are in $[0,R]$, then $v$ gives at most $x_v/2$ units and receives at most $(R-x_v)/2$ units.
Hence all balances remain in $[0,R]$. If $a$ is the smallest balance, $v$ gives at most $(x_v-a)/2$ units, so the smallest
balance never decreases. The sum of all balances and reserves is always $\ell hR$. Therefore at most $\ell hR/H=K$ agents have at least $H$ units.

\subsection{Number of rounds}
\begin{proof}[Proof of Theorem~\ref{t:degree}]
Assume $h\ge n$. We measure by a sum of squares how far the balances are from $R$, and we show that this sum decreases by at
least a constant multiple of $1/h$ in every round in which some balance is smaller than $H$.

We first show that the reserves are large enough. If they were unlimited, every leader would have the balance $R$ after each round, and the
total amount taken from the reserves would be the sum of the balances of the other agents. This sum is at most $(n-\ell)R\le(h-1)R$,
which is the reserve of a single leader. Hence the reserves are sufficient.

Put $z_v=1-x_v/R$ and $\mathcal E=\sum_v z_v^2$. Every leader has $z_v=0$.
Let $\Lambda$ be the weighted Laplacian of the current snapshot $G_t$. This is the matrix with diagonal
entries $\sum_{u:uv\in E_t}w_{uv}$, off-diagonal entries $-w_{uv}$ on
edges, and zero elsewhere. Let $\Lambda_0$ and $z_0$ be the restrictions of $\Lambda$ and $z$ to the agents that are
not leaders. Without rounding, one round would replace $z_0$ by $(I-\Lambda_0)z_0$, where $I$ is the identity matrix.
Let $y_0$ be any real vector indexed by the agents that are not leaders, and let $y$ be its extension by zero to all agents.
Then
\[
 0\le y_0^\top \Lambda_0y_0
 =\sum_{uv\in E_t}w_{uv}(y_u-y_v)^2
 \le 2\sum_u y_u^2\sum_{v:uv\in E_t}w_{uv}\le \|y_0\|_2^2.
\]
Hence the eigenvalues of $\Lambda_0$ lie in $[0,1]$. Since $1-(1-\lambda)^2\ge\lambda$ for $\lambda\in[0,1]$, a decomposition of $z_0$ into eigenvectors shows that the decrease of $\mathcal E$
without rounding would be at least
\[
                z_0^\top \Lambda_0 z_0=\sum_{uv\in E_t}w_{uv}(z_u-z_v)^2.
\]
Suppose that $x_{v_0}<H$ for some agent $v_0$, that is, $z_{v_0}>1/2$. Let $\pi$ be a shortest path from $v_0$ to a leader in this snapshot. We
estimate the weights along $\pi$ as in Lemma~21 of~\cite{metropolis}. If an agent had neighbors at two positions of $\pi$ that
differ by more than two, there would be a shorter path. Hence every agent has at most three neighbors on $\pi$, and
$\sum_{u\in\pi}\deg(u)\le3n$. Since $1/w_{uv}\le2(\deg(u)+\deg(v))$ and each agent
belongs to at most two edges of $\pi$, it follows that $\sum_{uv\in\pi}1/w_{uv}\le4\sum_{u\in\pi}\deg(u)\le12n$.
Since $z$ is zero at the end of $\pi$, the Cauchy--Schwarz inequality gives
\[
       \sum_{uv\in\pi} w_{uv}(z_u-z_v)^2
       \ge \frac{z_{v_0}^2}{\sum_{uv\in\pi}1/w_{uv}}>\frac1{48h}.
\]
We now take the rounding into account. It changes the transfer along each edge by less than one unit, and hence each entry
of $z$ by at most $h/R$. The vectors with and without rounding lie in $[0,1]^n$, so the sums of their squared entries differ
by at most $2h^2/R=1/(128h)$. Therefore $\mathcal E$ decreases by more than $1/(48h)-1/(128h)>1/(96h)$.

At the beginning, $\mathcal E\le h$. Hence there is a round after which all balances are at least $H$, and this remains true
because the smallest balance never decreases. A trial with $h\ge n$ thus succeeds, and the last guess satisfies $h<2n$.
All trials and alarms take $O(n^2)$ rounds and give a population bound $U<4\ell n\le4n^2$. The application of Theorem~\ref{t:loose} to
the flagged inputs takes $O(n^2+U)=O(n^2)$ further rounds.
\end{proof}

\section{Logarithmic messages without known degrees}\label{sec:clipped}
We prove Theorem~\ref{t:clip}. The bound $O(n^3)$ for \LM{} follows from the previous sections. The agents compute $U<8n$ by
Algorithm~1 in $O(n^3)$ rounds and then apply Theorem~\ref{t:loose} to the flagged inputs, which takes $O(n^2)$ rounds. In the
rest of the section, a snapshot diameter bound $d$ is known, and we prove the bound $O(n^2\min\{d,n\})$ for \LM\given{d}.

The rule of Section~\ref{sec:metropolis} cannot be used here, because an agent does not know its degree when it sends.
Charron-Bost and Lambein-Monette~\cite{maxmetropolis} replace the current degree by the largest degree observed so far, and the balances still converge to their average. However, an agent whose
degree is larger than all its previous ones may then give away more units than it has. If balances can be negative, the total credit does
not bound the number of agents that pass the test. Therefore we return to the method of
Section~\ref{sec:bit}, in which some transfers may be unpaid. With logarithmic messages, an agent can report by how much its balance
exceeds $H$. We truncate this number to limit the credit that one unpaid transfer creates.

\subsection{One trial}
The guesses are again $h=\ell,2\ell,4\ell,\ldots$. Let $d_h=\min\{d,h\}$ and $(y)_+=\max\{y,0\}$, and put
\[
       H=128h^2,\qquad R=2H,\qquad K=4h,\qquad
       f(x)=\min\{H,(x-H)_+\}.
\]
At the beginning of a trial all agents are active, each leader has $hR/\ell$ units, and all other agents have none. There are
$64h^2d_h$ transfer rounds. In each of them, agent $v$ broadcasts the number $r_v=f(x_v)$ if it is active and $r_v=0$ if it is
inactive. On an edge $uv$, agent $v$ offers to $u$ the amount
\[
                     p_{vu}=\left\lfloor
                     \frac{(r_v-r_u)_+}{16h}\right\rfloor .
\]
At most one of the numbers $p_{vu}$ and $p_{uv}$ is positive. After the round, each active agent $v$ knows the total amounts
$\pay_v=\sum_u p_{vu}$ and $\gain_v=\sum_u p_{uv}$ that it has offered and that it has been offered, where $u$ ranges over its neighbors. The agent pays only with the credit above $H$ that it had before the round. If $\pay_v>(x_v-H)_+$, this credit is not sufficient. Then agent $v$
keeps its old balance, ignores the units offered to it, and is inactive in all remaining transfer rounds. Otherwise it replaces $x_v$ by
$\min\{hR,x_v-\pay_v+\gain_v\}$. The test $x_v\ge H$ and the alarm of $K$ rounds follow, and the agents return $U=K$ if all of them have passed.

\subsection{Analysis}
\begin{proof}[Proof of Theorem~\ref{t:clip} for a known $d$]
\emph{Fewer than $K$ agents qualify, for every value of $n$.}
We argue as in Lemma~\ref{l:cap}. Again, an agent qualifies when its balance
reaches $H$ for the first time. An agent that makes a positive offer has more than $H$ units, and it keeps at least $H$ units
if it pays. Hence qualified agents remain qualified. Suppose that at least $K$ agents qualify, and let $S$ be the set of
the first $K$ of them. Until $S$ is complete, all positive offers are made by agents of $S$. Each agent of $S$ becomes inactive
at most once, and its unpaid offers are at most $H/(16h)$ for each neighbor. No other operation increases the credit of $S$. After the first round in which at least $K$ agents have qualified, we would have $4hH=KH\le hR+K^2H/(16h)=3hH$, a
contradiction. By Lemma~\ref{l:alarm}, the agents make a common and correct decision after the alarm.

\emph{The total credit is constant if $h\ge n$.}
Every agent has fewer than $h$ neighbors, so its offers sum to at most $f(x_v)/16\le(x_v-H)_+$. Hence every agent pays and
remains active. The numbers $x_v-\pay_v+\gain_v$ are nonnegative and have sum $hR$. Therefore the minimum with $hR$ has no
effect, and the total credit is always $hR$. In every round, some agent has at least $R$ units and sends $H$.

\emph{All agents qualify if $h\ge n$.}
We use the potential
\[
                \Phi(x)=\sum_{v\in V}\int_0^{x_v} f(\xi)\,d\xi .
\]
Let $x$ and $x'$ be the balance vectors before and after a round, and let $\eta_v=x'_v-x_v$. Since
$|f(x_v+\xi)-f(x_v)|\le|\xi|$ for all $\xi$, integration gives
\[
       \Phi(x')-\Phi(x)\le\sum_v f(x_v)\eta_v+\tfrac12\sum_v\eta_v^2 .
\]
In the following sums, each edge occurs once and is written as $vu$ with $r_v\ge r_u$. Since $p_{vu}$ units move from $v$ to $u$ and
$f(x_v)=r_v$, the first sum on the right is
\[
        -\sum_{vu} p_{vu}(r_v-r_u)\le-16h\sum_{vu}p_{vu}^2 .
\]
By the Cauchy--Schwarz inequality at each agent, $\sum_v\eta_v^2\le2h\sum_{vu}p_{vu}^2$. Hence $\Phi$ decreases by at least
$15h\sum_{vu}p_{vu}^2$.

Suppose that some agent is not qualified. In the current snapshot, a path of at most $\min\{d,n-1\}\le d_h$ edges joins it to an agent that
broadcasts $H$. The unqualified agent broadcasts $0$, so the differences of the numbers $r_v$ along the path have sum at
least $H$. Rounding down loses less than one unit for each edge. Hence the sum of the transferred amounts along the path is at least
$H/(16h)-d_h\ge7h$. By the Cauchy--Schwarz inequality, the sum of their squares is at least $49h^2/d_h$. Therefore $\Phi$
decreases by at least $735h^3/d_h$ in every such round.

At the beginning, $\Phi\le HhR=32768h^5$. Since $\Phi\ge0$, all agents qualify within $64h^2d_h$ rounds, and the trial succeeds.
Let $h_*<2n$ be the last guess. All trials and alarms take $O(h_*^2d_{h_*})$ rounds and $O(\log(n+1))$ bits of working memory, and they give $U=4h_*<8n$. Then Theorem~\ref{t:loose} is applied to the flagged inputs in $O(n^2)$ further rounds, for which more memory is needed.
\end{proof}

\section{Lower bounds for the transfer rules}\label{discussion}
In Algorithm~1 and in the algorithm of Section~\ref{sec:clipped}, every trial has a fixed number of transfer rounds. Even if the agents could
stop the transfers as soon as all of them have qualified, the order $n^3$ would not improve on a path, where $d\ge n-1$.

\begin{prop}[Credit transfer along a path]\label{p:path}
Suppose that every snapshot is the same path with $n\ge2$ agents and that the only leader is an endpoint. In a trial of Algorithm~1 with
the guess $h=n$, at least $8n^2(n-1)$ transfer rounds are necessary until all agents have qualified. In a trial of the algorithm of
Section~\ref{sec:clipped} with $h=n$ and any $d\ge n-1$, this number is $\Omega(n^3)$.
\end{prop}
\begin{proof}
Let the agents be $0,\ldots,n-1$ in the order of the path, where $0$ is the leader. We estimate how fast credit moves away
from the leader. Let $W(x)=\sum_{j=0}^{n-1} j x_j$. At the beginning $W=0$. When all agents have qualified,
$W\ge Hn(n-1)/2$. Since $h=n$, all transfers are paid and no credit is lost. Moving one unit from $j$ to $j+1$ increases
$W$ by one.

In Algorithm~1 let $a_j$ be the bit sent by agent $j$. The net transfer from $j$ to $j+1$ is $a_j-a_{j+1}$. Hence $W$ changes in one round by $\sum_{j=0}^{n-2}(a_j-a_{j+1})=a_0-a_{n-1}\le1$. Since $H=16n$, at least $8n^2(n-1)$ rounds are
necessary.

In the algorithm of Section~\ref{sec:clipped}, the net transfer from $j$ to $j+1$ differs from $(r_j-r_{j+1})/(16n)$ by less
than one. Hence $W$ increases by at most $H/(16n)+n-1<9n$ in one round. Since $H=128n^2$, the necessary number of rounds is
$\Omega(n^3)$.
\end{proof}

The proposition also yields a lower bound for complete executions in which every trial stops its transfers as soon as all agents have qualified.
Let $n\ge4$ be a power of two. Fewer than $4h$ agents can qualify in a trial with guess $h$. Hence all trials with $h\le n/4$ fail, and
the trial with $h=n/2$ takes place. All degrees are at most $h$ in this trial, so the argument above applies with $h=n/2$ and the
corresponding value of $H$. If all agents qualify, $\Omega(n^3)$ transfer rounds are necessary. Otherwise the trial has its full number of
transfer rounds, which is also $\Omega(n^3)$. In this sense, our bound for Algorithm~1 is tight up to a constant factor, and so is the bound in Section~\ref{sec:clipped} if $d$ is of
order~$n$.

\section{Networks that are connected only over several rounds}\label{sec:window}
We now assume, as in~\cite{full}, that only the union of the snapshots of any $\tau$ consecutive rounds is connected. The number $\tau$ must
be known, since otherwise the tasks cannot be solved~\cite[Lemma~1]{kmspace}. For
logarithmic messages and $\ell=1$, the bound in~\cite{congested} is then $O(\tau n^3)$ rounds.

\begin{cor}[Connectivity over several rounds]\label{c:windows}
Let $\tau,\mu\ge1$ be integers known to all agents. Suppose that, for any $\tau$ consecutive rounds, the union of the snapshots
is connected, and every two agents are joined by at most $\mu$ edges in total, where an edge is counted once for each round in which it occurs. (For simple
snapshots, this always holds with $\mu=\tau$.) If $\ell\ge1$ is known, the agents can solve \CC{} with one-bit messages and simultaneous termination in
$O(\tau n^3(\mu+\log(n+1)))$ rounds. They can solve \IM{} in $O(\tau n^3(\mu+\log(n+1))+\tau n q'\B)$ rounds, where $q'$ is the
number of distinct pairs $(\lambda_v,b_v)$.
\end{cor}
\begin{proof}
The rounds are divided into blocks of $\tau$ consecutive rounds. In each block, every agent sends the same bit $\tau$ times and
adds up the numbers of zeros and ones that it receives. A block thus simulates one round on a connected multigraph in which any two agents are joined by at most $\mu$ edges. We describe the
necessary changes. In Algorithm~1 we put $R=32\mu h$, $H=16\mu h$, and $K=4h$. A sender now defaults if $p_0>\mu h$. The thresholds are the $14\mu h+1$ integers from $H+\mu h$ to $R-\mu h$, and there are
again $8h^2$ sweeps.

\emph{Fewer than $K$ agents qualify.} In the proof of Lemma~\ref{l:cap}, at most $\mu K^2$ unpaid units are added to the
credit of $S$. Hence $K$ qualified agents would imply $64\mu
h^2=KH\le hR+\mu K^2=48\mu h^2$, a contradiction.

\emph{All agents qualify if $h\ge n$.} Let $n\ge2$. The degree of an agent in the multigraph is at most $\mu(n-1)<\mu h$, so
every sender pays and no credit is lost. In~\eqref{eq:dominate} we replace the condition $\beta_k\ge4$ by $\beta_k\ge4\mu$. In
the proof of Lemma~\ref{l:step}, at most $\mu ab$ units enter $Q$. The same computation gives
$\sum_{v\in Q}x_v\le\Gamma_k-2\mu ab$ and therefore $\sum_{v\in Q}x'_v\le\Gamma_k-\mu ab$. Lemma~\ref{l:lower} holds if
$\beta_m\ge4\mu+2$, and productive rounds are defined by this condition. In an unproductive round, $0\le\gamma_m-\theta\le4\mu$.
As in Lemma~\ref{l:sweep}, a sweep with $P$ productive rounds has at most $(4\mu+1)(n-1)+P\le5\mu(h-1)+P$ unproductive ones.
If some agent is not qualified at the end of the sweep, then
\[
 P\ge\tfrac12\bigl(14\mu h+1-5\mu(h-1)\bigr)>\tfrac92\mu h .
\]
The initial profile $\topk_k(x^0)+2\mu k(n-k)$ has a sum below $33\mu h^3$, whereas $8h^2$ such sweeps would decrease the sum by
more than $36\mu h^3$. Hence all agents qualify. Algorithm~1 thus takes $O(\mu n^3)$ simulated rounds and returns $U<8n$.

\emph{Solving the tasks.} The agents run a single trial of the cut procedure with $s=U$. They replace the test $\kappa_v\ge s$ by
$\kappa_v\ge\mu s$ and use $L(\mu s)$ digits. All floods are long enough because $s\ge n$, and~\eqref{eq:cut} counts each edge
with its multiplicity. The trial takes $O(n^3\log(\mu n+1))=O(n^3(\mu+\log(n+1)))$ simulated rounds. After computing $n$, the
agents reconstruct the input multiset as in Section~\ref{sec:trie}, with $L(\mu n)$ digits. Each simulated round takes $\tau$ rounds, which gives both bounds.
\end{proof}

\section{Conclusions}\label{sec:end}
We have shown that agents with one-bit messages can solve \OBC{} in $O(n^3\log(n+1))$ rounds. This is also the best known bound
for agents that are given a population bound $U=O(n)$ in advance. The computation of a population bound takes only $O(n^3)$
rounds, and by Section~\ref{discussion} ending the trials of
Algorithm~1 earlier would not improve this order. Two questions remain open for
one-bit messages. Can the factor $\log(n+1)$, which comes from the cut procedure, be avoided? Is there a lower bound for
\OBC{} that holds for all algorithms and grows faster than $n$? The second question is asked in~\cite{congested} for logarithmic
messages.

With logarithmic messages, Theorem~\ref{t:loose} solves \LM{} in $O(n^2)$ rounds as soon as the agents know a population bound
$U=O(n^2)$. We can compute such a bound in $O(n^2)$ rounds for \LM\given{\deg}, and for \LM\given{d} if $d$ is constant. Can the agents compute such a bound in $O(n^2)$ rounds without information about
the network? The transfer rules of Sections~\ref{sec:bit}
and~\ref{sec:clipped} are not sufficient. In both rules, the net transfer along an edge $uv$ is, up to rounding, a difference $\varphi(r_u)-\varphi(r_v)$, where $r_u$ and $r_v$ are the
messages and $0\le\varphi\le\varphi_{\max}$ for some number $\varphi_{\max}$. If we neglect the rounding, the quantity $W$ from the proof of
Proposition~\ref{p:path} grows by at most $\varphi_{\max}$ in each round on a path. Our proof of~(P2) requires that $H$ is at least of order
$h\varphi_{\max}$. This leads again to $\Omega(n^3)$ rounds. A quadratic algorithm thus seems to require a different transfer rule or a
different proof of~(P2).

\begingroup\small
\lead{Computational checks}The accompanying Python scripts test the statements on small instances. The script \texttt{verify\_one\_bit.py} checks Lemma~\ref{l:step} in
252,324 configurations on all connected graphs with at most four agents. It also checks Lemmas~\ref{l:lower} and~\ref{l:sweep} during
trials of Algorithm~1, and it simulates the two logarithmic transfer rules, the algorithm of
Section~\ref{sec:ratios}, the cut procedure, and the setting of Section~\ref{sec:window}. The script \texttt{verify\_end\_to\_end.py} simulates 676 complete
executions for Theorem~\ref{t:loose}, Lemma~\ref{l:looseone}, and \OBC. 
\par\endgroup
{\small
\setlength{\bibsep}{2pt}
\bibliographystyle{unsrtnat}
\bibliography{references}}

@article{full,
  author  = {Di Luna, Giuseppe A. and Viglietta, Giovanni},
  title   = {Optimal computation in anonymous dynamic networks},
  journal = {Journal of the ACM},
  year    = {2026},
  doi     = {10.1145/3837064},
  note    = {Published online 12 October 2026. Theorem numbering follows arXiv:2207.08061v11}
}

@misc{directed,
  author       = {Di Luna, Giuseppe A. and Viglietta, Giovanni},
  title        = {Computation in anonymous directed dynamic networks: Exact worst-case termination time and network-wise intractability},
  howpublished = {arXiv:2611.01761},
  year         = {2026},
  url          = {https://arxiv.org/abs/2611.01761}
}

@article{congested,
  author  = {Di Luna, Giuseppe A. and Viglietta, Giovanni},
  title   = {Efficient computation in congested anonymous dynamic networks},
  journal = {Distributed Computing},
  volume  = {38},
  number  = {2},
  pages   = {95--112},
  year    = {2025},
  doi     = {10.1007/s00446-025-00481-z}
}

@misc{bit,
  author       = {Blanc, Thibaut and Di Luna, Giuseppe A. and Viglietta, Giovanni},
  title        = {Computing in anonymous dynamic networks with one-bit communications},
  howpublished = {arXiv:2607.08358v2},
  year         = {2026},
  url          = {https://arxiv.org/abs/2607.08358}
}

@article{km,
  author  = {Kowalski, Dariusz R. and Mosteiro, Miguel A.},
  title   = {Polynomial anonymous dynamic distributed computing without a unique leader},
  journal = {Journal of Computer and System Sciences},
  volume  = {123},
  pages   = {37--63},
  year    = {2022},
  doi     = {10.1016/j.jcss.2021.07.002}
}

@article{kmspace,
  author  = {Kowalski, Dariusz R. and Mosteiro, Miguel A.},
  title   = {Anonymous adversarial dynamic networks with logarithmic memory and communication},
  journal = {Theoretical Computer Science},
  volume  = {1066},
  pages   = {115740},
  year    = {2026},
  doi     = {10.1016/j.tcs.2025.115740},
  note    = {Preliminary version: arXiv:2202.07167}
}

@article{metropolis,
  author  = {Charron-Bost, Bernadette},
  title   = {Geometric bounds for convergence rates of averaging algorithms},
  journal = {Information and Computation},
  volume  = {285, part B},
  pages   = {104909},
  year    = {2022},
  doi     = {10.1016/j.ic.2022.104909}
}

@inproceedings{maxmetropolis,
  author    = {Charron-Bost, Bernadette and Lambein-Monette, Patrick},
  title     = {Computing outside the box: Average consensus over dynamic networks},
  booktitle = {1st Symposium on Algorithmic Foundations of Dynamic Networks (SAND 2022)},
  series    = {LIPIcs},
  volume    = {221},
  pages     = {10:1--10:16},
  year      = {2022},
  doi       = {10.4230/LIPIcs.SAND.2022.10}
}
\end{document}